\documentclass[11pt,a4paper]{article}
\usepackage[margin=2.5cm]{geometry}
\usepackage{amsmath,amssymb,bm}
\usepackage{graphicx}
\usepackage{booktabs}
\usepackage[section]{placeins}
\usepackage[hidelinks]{hyperref}

\newcommand{\Rey}{\mathit{Re}}
\newcommand{\Ma}{\mathit{Ma}}
\newcommand{\St}{\mathit{St}}
\newcommand{\dd}{\mathrm{d}}
\newcommand{\ii}{\mathrm{i}}
\graphicspath{{figures/}}

\title{Suppression of vortex shedding in compressible flow past a sphere}
\author{Zhicheng Wang$^{1}$, Michael Triantafyllou$^{2}$ and George Em Karniadakis$^{1}$\thanks{Email address for correspondence: George\_Karniadakis@brown.edu}\\[6pt]
{\small $^{1}$Division of Applied Mathematics, Brown University, Providence, RI 02906, USA}\\
{\small $^{2}$Department of Mechanical Engineering, Massachusetts Institute of Technology,}\\
{\small Cambridge, MA 02139, USA}}
\date{}

\begin{document}
\maketitle

\begin{abstract}
Vortex shedding behind a sphere weakens and eventually disappears as Mach number increases. We investigate this suppression using direct numerical simulations (DNS), stability analysis, and body-free simulations. DNS at $\Rey = 1000$, validated against drag, shedding-frequency, and bow-shock data, show hairpin shedding at $\Ma = 0.3$ and $0.8$, hairpin loops forming only far downstream along counter-rotating vortices at $\Ma = 1.35$, and a steady vortex pair at $\Ma = 1.5$. The peak local absolute growth rate of the first azimuthal (helical) mode decreases from $0.25$ at $\Ma = 0.3$ to $0.04$ at $\Ma = 1.35$ and becomes negative at $\Ma = 1.5$. Tracking the growth of small helical disturbances on steady axisymmetric flows gives a critical Mach number that rises from $0.80$ to $2.00$ over $\Rey = 300$--$5000$, fitted by $\Ma_c = 1.21\,(\Rey/1000)^{0.32}$. To isolate compressibility from changes in mean velocity, we extend the body-free method for incompressible cylinder wakes to the compressible sphere wake by removing the sphere and prescribing a streamwise velocity profile extracted from the time-averaged DNS wake at the inlet. The same inflow velocity profile sustains three-dimensional hairpin shedding at $\Ma = 0.3$ but produces steady axisymmetric wakes at $\Ma = 1.35$ and $1.5$. The corresponding peak local absolute growth rate falls from $0.30$ to $0.03$ or less and then to $-0.02$. At $\Ma = 1.35$, a sequential decomposition of the simulated profiles attributes approximately 80\% of the local growth-rate reduction to finite sound speed.
\end{abstract}

\section{Introduction}

As the Reynolds number increases in incompressible flow past a sphere, the steady axisymmetric wake first develops a steady pair of streamwise vortices and then becomes unsteady \cite{natarajan1993,johnson1999,ghidersa2000}. By $\Rey = 1000$, the wake sheds hairpin vortices \cite{tomboulides2000,sakamoto1990}. Compressibility has the opposite effect: direct numerical simulations (DNS) at the same Reynolds number show that increasing Mach number weakens shedding and eventually produces a steady wake \cite{nagata2020}. Global stability analyses near onset likewise show that the bifurcation thresholds shift to higher Reynolds numbers as Mach number increases into the low-supersonic regime \cite{sansica2018}.

Why compressibility stabilizes the wake is less clear because increasing Mach number changes the recirculating velocity field, wake-core density, and pressure-disturbance propagation speed simultaneously. For high-subsonic axisymmetric wakes near onset, Meliga, Sipp and Chomaz \cite{meliga2010} used adjoint sensitivity analysis to distinguish base-flow changes from direct effects on disturbances and found that base-flow changes dominated. Whether this remains true for established shedding far above onset and at supersonic Mach numbers is unknown. Here we investigate whether compressibility can suppress established shedding at $\Rey = 1000$ while holding fixed an inflow velocity profile extracted from low-Mach-number DNS that sustains vortex shedding.

To separate these effects, we use body-free simulations, prescribing a fixed inlet velocity profile while varying the target density and sound speed. This control is unavailable with the sphere present. The approach builds on studies of absolute instability in the cylinder near wake \cite{triantafyllou1986}. Triantafyllou and Karniadakis \cite{triantafyllou1990} recovered a two-dimensional vortex street without the cylinder by prescribing its time-averaged wake velocity profile at $\Rey = 100$. Chan \emph{et al.} \cite{chan2006} later obtained similar vortex patterns in wakes with and without a cylinder, and Wang \emph{et al.} \cite{wang2026} extended the approach to three-dimensional turbulent cylinder wakes.

\begin{figure}[!htbp]
\centering
\includegraphics[width=0.95\textwidth]{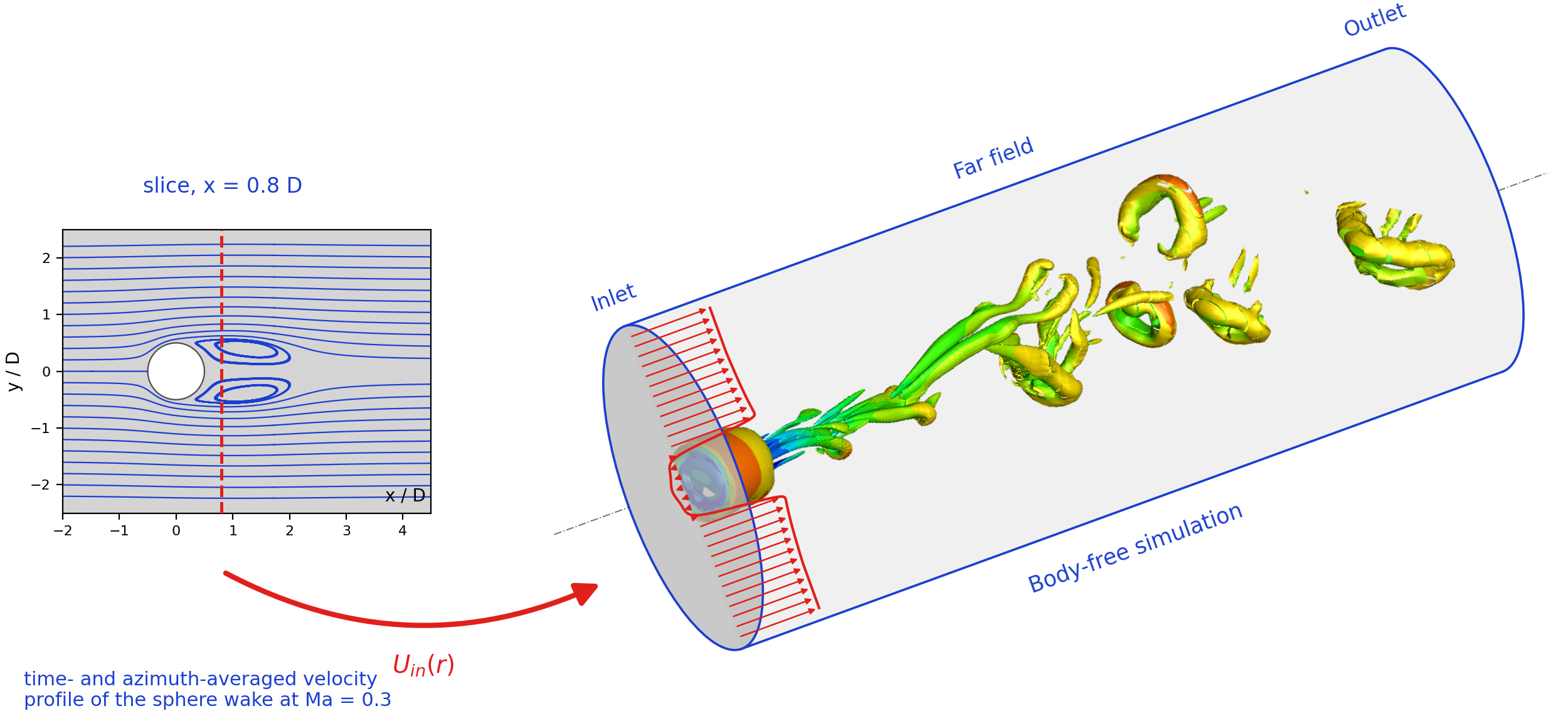}
\caption{Body-free simulation of the sphere wake. Left: mean streamlines in a meridional plane from the DNS of sphere wake at $\Rey = 1000$ and $\Ma = 0.3$, showing the profile-extraction station at $x = 0.8$. Right: the body-free domain, with $U_{in}(r)$ prescribed at the inlet and no sphere present. Vortices are shown by $Q = 0.1$ isosurfaces from the body-free simulation at $\Ma = 0.3$, colored by local Mach number.}
\label{fig:master}
\end{figure}

Simulations without a sphere have also been used to study the intermediate and far wake. Temporal computations initialized the wake with a mean velocity deficit and superimposed turbulence \cite{gourlay2001,dommermuth2002,diamessis2011}, embedded vortex rings \cite{redford2015}, or an instantaneous field from a simulation with the sphere \cite{pasquetti2011}. VanDine \emph{et al.} \cite{vandine2018} simulated a spatially developing wake at $\Rey = 3700$ using time-dependent inflow from a DNS of the sphere wake. These incompressible flow studies did not address compressibility or shedding suppression. Here, we prescribe a steady axisymmetric inflow taken from within the recirculation region, from which the body-free wake develops and sustains three-dimensional hairpin shedding. Figure~\ref{fig:master} illustrates the simulation.

The present work makes four contributions. First, we show that a steady axisymmetric inflow extracted from the mean near wake of a sphere regenerates three-dimensional hairpin shedding without the sphere. To our knowledge, this is the first body-free simulation of a compressible three-dimensional wake. Second, shedding disappears as Mach number increases even though the inlet velocity profile is fixed and no bow shock is present. The body-free configuration makes this comparison possible. Third, we determine the critical Mach number for near-wake shedding over $\Rey = 300$--$5000$ and confirm it with three-dimensional simulations. Fourth, local stability analysis identifies lower sound speed acting on disturbances as the main contributor to the reduction in absolute growth, with changes in the mean velocity and density profiles contributing less.

The paper proceeds as follows. First, we simulate flow past a sphere at $\Rey = 1000$ and $\Ma = 0.3$--$1.5$ using a cylindrical extension of the compressible Nektar solver, and compare drag, shedding frequency, and bow-shock properties with reference data. Second, we analyze the local stability of the time- and azimuthally averaged wakes and track disturbance growth on steady axisymmetric base flows to determine the critical Mach number for near-wake shedding. Finally, we prescribe the mean velocity profile from the $\Ma = 0.3$ sphere wake in body-free simulations and lower the inflow sound speed while keeping this velocity profile fixed, using either the reference density profile or a lighter wake core as the target state. These cases test whether an inflow that sustains shedding at low Mach number also sustains it at supersonic Mach numbers. Local stability analysis then separates the effects of sound speed and density on helical-mode growth.

Throughout the paper, we nondimensionalize the flow using the sphere diameter $D$, free-stream velocity $U_\infty$, and free-stream density $\rho_\infty$. The Reynolds and Mach numbers are $\Rey = \rho_\infty U_\infty D/\mu_\infty$ and $\Ma = U_\infty/a_\infty$, where $\mu_\infty$ and $a_\infty$ are the free-stream viscosity and sound speed. The streamwise coordinate $x$ is measured from the sphere center, $r$ is the distance from the wake axis, and $\theta$ is the azimuthal angle. Frequencies are reported as Strouhal numbers, $\St = fD/U_\infty$.

\section{Numerical Methods}
In this section, we first present the compressible flow solver in cylindrical coordinates, and then we describe the DNS and body-free configurations. Finally, we present the stability methods, that is, the local stability analysis, the steady axisymmetric base flows, and the disturbance-growth simulations that we use to determine the critical Mach number.

\subsection{Compressible Navier--Stokes solver}
\label{sec:solver}

All simulations use an extension of the compressible Navier--Stokes solver in Nektar. The original two-dimensional spectral/$hp$ formulation was presented by Lomtev \emph{et al.} \cite{lomtev1998}. We extend the solver from a spanwise-periodic domain to cylindrical coordinates, using discontinuous Galerkin (DG) spectral elements in the meridional plane and a Fourier expansion in the azimuthal direction. The flux divergence and the viscous stresses include the cylindrical-coordinate terms. At the axis, the interface fluxes are evaluated using the state across the axis, and a polar filter limits the azimuthal modes near the axis. For the body-free simulations, we prescribe inlet profiles so that the sound speed and the density can be varied while the inflow velocity remains fixed (see \S\ref{sec:bf}).

\paragraph{Governing equations.}
We denote the conserved state by $\bm Q = (\rho,\rho u,\rho v,\rho w,E)$, where $u$, $v$, and $w$ are the axial, radial, and azimuthal velocities, respectively, and $E$ is the total energy per unit volume. The compressible Navier--Stokes equations in cylindrical coordinates can then be written as
\begin{equation}
\frac{\partial \bm Q}{\partial t}
+ \frac{\partial \bm F_x}{\partial x}
+ \frac{1}{r}\frac{\partial(r\bm F_r)}{\partial r}
+ \frac{1}{r}\frac{\partial \bm F_\theta}{\partial\theta}
= \bm S,
\qquad
\bm S = \frac{1}{r}\bigl(0,\ 0,\ p+\rho w^2-\tau_{\theta\theta},\ -\rho vw+\tau_{r\theta},\ 0\bigr),
\label{eq:ns}
\end{equation}
where $\bm F_x$, $\bm F_r$, and $\bm F_\theta$ contain the convective minus the viscous fluxes, and $\bm\tau$ is the viscous stress tensor. We expand the radial divergence as $\partial\bm F_r/\partial r+\bm F_r/r$ and combine the geometric terms before dividing by $r$. The azimuthal column of the velocity-gradient tensor contains $(1/r)\partial_\theta u$, $(1/r)(\partial_\theta v-w)$, and $(1/r)(\partial_\theta w+v)$.

We assume a perfect gas with specific-heat ratio $\gamma=1.4$, so that the pressure, temperature, and local sound speed are given by
\[
p=(\gamma-1)\left(E-\tfrac12\rho|\bm u|^2\right),
\qquad p=\rho RT,
\qquad a=\sqrt{\gamma p/\rho},
\]
where $R$ is the specific gas constant. The viscous stress tensor and the heat flux vector are
\[
\bm\tau=\mu\left[\nabla\bm u+(\nabla\bm u)^T-\tfrac23(\nabla\cdot\bm u)\bm I\right],
\qquad
\bm q=-\kappa\nabla T,
\]
with $\kappa=\mu c_p/\mathit{Pr}$ and $\mathit{Pr}=0.72$. Viscosity follows Sutherland's law,
\begin{equation}
\frac{\mu}{\mu_\infty}
=\left(\frac{T}{T_\infty}\right)^{3/2}
\frac{1+S_\mu}{T/T_\infty+S_\mu},
\qquad
S_\mu=\frac{110.4\ \mathrm{K}}{T_\infty}=0.383,
\end{equation}
which corresponds to air at a free-stream temperature of $288$~K.

\paragraph{Meridional DG discretization.}
We partition the meridional plane into quadrilateral elements with curved edges along the sphere. On each azimuthal plane, the solution within an element $\Omega_e$ is expanded in a tensor-product polynomial basis $\phi_j(x,r)$ of degree $P$,
\begin{equation}
\bm Q(x,r,t)\big|_{\Omega_e}
= \sum_{j=1}^{(P+1)^2}\hat{\bm Q}_j^e(t)\,\phi_j(x,r).
\end{equation}
The expansion is discontinuous across element edges. Multiplying equation~\eqref{eq:ns} by a test function $\phi_i$ and integrating the meridional flux divergence by parts gives
\begin{equation}
\int_{\Omega_e}\phi_i\frac{\partial\bm Q}{\partial t}\,\dd\Omega
= \int_{\Omega_e}\nabla\phi_i\cdot\bm F\,\dd\Omega
- \oint_{\partial\Omega_e}\phi_i\,\bm F^{*}\!\cdot\bm n\,\dd s
+ \int_{\Omega_e}\phi_i\left(
\bm S-\frac{\bm F_r}{r}
-\frac{1}{r}\frac{\partial\bm F_\theta}{\partial\theta}
\right)\dd\Omega,
\label{eq:weak}
\end{equation}
where $\bm F=(\bm F_x,\bm F_r)$ is the meridional flux, $\bm n$ is the outward normal, and $\bm F^{*}$ is the numerical edge flux. The nonlinear fluxes are over-integrated using $N_q = 2P+2$ Gauss--Lobatto points in each direction, which is the number required to integrate cubic nonlinearities exactly, see \cite{karniadakis2005}.

Adjacent elements are coupled through the edge fluxes. For the convective fluxes, we use Roe's approximate Riemann solver \cite{roe1981} with Harten's entropy fix \cite{harten1983}; the solver resolves two acoustic waves, one entropy wave, and two shear waves associated with the meridional tangential and the azimuthal momentum components. For the viscous fluxes, we use the second Bassi--Rebay scheme (BR2) \cite{bassi1997}, in which the velocity and temperature gradients include liftings of the jumps across element edges. The viscous edge flux is the average of the contributions from the two sides, with a penalty factor of $4$ applied to the lifting associated with that edge.

\paragraph{Azimuthal discretization.}
In the azimuthal direction, we use $N_\theta$ equally spaced planes over $0\le\theta<2\pi$, each of which carries a meridional DG solution. The azimuthal derivatives are evaluated using fast Fourier transforms. To control aliasing, the $2/3$ rule retains wavenumbers up to $m_c=\lfloor N_\theta/3\rfloor$ and removes all higher modes.

Within the retained range, we employ spectral vanishing viscosity \cite{tadmor1989} to damp the highest azimuthal modes. Specifically, we add the term $-\epsilon q_m m^2\tilde{\bm Q}_m$ to the equation for the Fourier coefficient $\tilde{\bm Q}_m$, with $\epsilon=1/m_c$ and
\begin{equation}
q_m=\exp\!\left[-\frac{(m-m_c)^2}{(m-m_c/2)^2}\right],
\qquad m_c/2<m\le m_c,
\end{equation}
and $q_m=0$ for $m\le m_c/2$.

The azimuthal spacing $r\Delta\theta$ decreases toward the axis, and so a polar filter further restricts the retained modes in each element to $m\le M_e$, where
\begin{equation}
M_e=\min\bigl(m_c,\ \max(1,\lceil m_c r_{\max,e}/r_f\rceil)\bigr),
\end{equation}
$r_{\max,e}$ is the maximum radius of the element, and $r_f=0.5$. We apply the filter to the numerators of the azimuthal terms before the division by $r$, and also to the state after each time step. Since $M_e$ is constant within each element, the filtering preserves the elementwise polynomial representation.

\paragraph{Treatment of the axis.}
The meridional mesh ends at $r=0$, but the flow continues across the axis. For the DG flux on an axis edge, we take the ghost state from $\theta+\pi$ with its radial and azimuthal velocities reversed. This continuation enforces regularity without an explicit pole condition. The $1/r$ terms in equation~\eqref{eq:ns} are evaluated at the quadrature points; at the axis points, where both the numerator and the denominator vanish, we replace the quotient by its limit, that is, the radial derivative of the numerator.

\paragraph{Boundary conditions.}
On the sphere we impose no-slip, adiabatic conditions, whereas at the outer boundaries we impose a far-field condition based on the free-stream Riemann invariants. The inflow conditions of the body-free simulations are discussed in \S\ref{sec:bf}.

\paragraph{Time integration.}
Let $\bm U$ denote the vector of the modal coefficients of $\bm Q$ over all elements and azimuthal planes. The spatial discretization then leads to the semi-discrete system $\dd\bm U/\dd t=\bm R(\bm U)$, which we advance in time using a three-stage, second-order, L-stable explicit-first-stage diagonally implicit Runge--Kutta scheme, ESDIRK2(3). With the diagonal coefficient $\lambda=1-1/\sqrt2$, the stages are
\begin{align}
\bm U^{(1)} &= \bm U^n, \nonumber\\
\bm U^{(2)} &= \bm U^n+\lambda\Delta t\bigl[\bm R(\bm U^{(1)})+\bm R(\bm U^{(2)})\bigr], \label{eq:esdirk}\\
\bm U^{(3)} &= \bm U^n+\Delta t\Bigl[\tfrac{1-\lambda}{2}\bm R(\bm U^{(1)})+\tfrac{1-\lambda}{2}\bm R(\bm U^{(2)})+\lambda\bm R(\bm U^{(3)})\Bigr], \nonumber
\end{align}
with $\bm U^{n+1}=\bm U^{(3)}$. We use implicit integration in order to relax the explicit stability restrictions that are imposed by the thin elements near the solid wall and by the small azimuthal spacing near the axis.

At each implicit stage, we collect the known terms in $\bm b$ and solve the nonlinear system
\[
\bm G(\bm U)=\bm U-\lambda\Delta t\,\bm R(\bm U)-\bm b=0
\]
using a Jacobian-free Newton--Krylov method \cite{knoll2004}. The Jacobian--vector products are approximated by $[\bm G(\bm U+\varepsilon\bm v)-\bm G(\bm U)]/\varepsilon$, and the Newton iteration is terminated when the residual has dropped to $10^{-2}$ of its initial value. The linear systems are solved by restarted GMRES \cite{saad1986} with a relative tolerance of $0.1$, 10 Krylov vectors, and at most four restarts.

To reduce the cost of the linear solves, we use right block-Jacobi preconditioning in GMRES. Each dense block $\bm J_e$ is the Jacobian of the in-plane residual with respect to the modal coefficients of one element on one azimuthal plane. We construct the blocks by finite differences, using element coloring to perturb nonadjacent elements simultaneously. Each block $\bm I-\lambda\Delta t\,\bm J_e$ is inverted directly; the inverses are stored in single precision and rebuilt every 200 time steps. We use $\Delta t=10^{-3}$ for the sphere-wake DNS and $5\times10^{-3}$ for the body-free simulations. In the latter, each implicit stage requires on average about 1.3 Newton iterations, with four GMRES iterations per Newton iteration.

\paragraph{Shock capturing.}
To stabilize shocks and under-resolved gradients, we combine the entropy viscosity method with finite-volume subcell blending. Following Guermond \emph{et al.} \cite{guermond2011}, we shift the entropy $S=\rho(\gamma-1)^{-1}\ln(p/\rho^\gamma)$ so that it is zero in the free stream, and we compute its residual,
\[
R_S=\frac{\partial S}{\partial t}+\nabla\cdot(\bm u S),
\]
where the time derivative is evaluated from the previous time step. The added viscosity is constant within each element and it is given by
\begin{equation}
\mu_E=\min\!\left(
c_E h^2\frac{\max_e\rho\;\max_e|R_S|}
{\tfrac12(S_{\max}-S_{\min})},
\quad
c_{\max}h\max_e\!\left[\rho(|\bm u|+a)\right]
\right),
\label{eq:evm}
\end{equation}
where $\max_e$ denotes a maximum over the element quadrature points on one azimuthal plane, $S_{\max}$ and $S_{\min}$ are the domain-wide entropy extrema, and $h=\sqrt{A}/(P+1)$ for element area $A$. We use $c_E=0.5$ and $c_{\max}=0.05$. The added viscosity enters both the stress tensor and the heat flux, with an artificial Prandtl number of $0.75$. We note that in smooth, resolved regions the entropy residual, and hence the added viscosity, remains small.

The subcell scheme blends the DG and finite-volume discretizations \cite{hennemann2021}. Within each element, the convective volume term is a weighted sum of the DG term and a first-order finite-volume term, with weights $1-\alpha$ and $\alpha$, respectively. The finite-volume term uses Roe fluxes between the $(P+1)\times(P+1)$ subcells associated with the Gauss--Lobatto nodes of the element. Both discretizations share the DG flux at the element boundaries, preserving conservation for any value of $\alpha$.

The blending factor is determined by the modal decay of $\rho p$, see \cite{persson2006,hennemann2021}. Denoting by $E_d$ the energy in the modes up to degree $d$, we define $\eta=(E_P-E_{P-1})/E_P$ and
\begin{equation}
\alpha=\frac{1}{1+\exp\bigl[-(s/\eta_0)(\eta-\eta_0)\bigr]},
\qquad
\eta_0=0.5\times10^{-1.8(P+1)^{1/4}},
\qquad
s=9.21,
\end{equation}
where $\eta_0$ is the threshold of the modal sensor. We also weight $\alpha$ by the Ducros sensor \cite{ducros1999}, so that the blending is concentrated near shocks and it is limited in vortical regions and boundary layers. Finally, after each time step a positivity limiter \cite{zhang2010} scales the element solution toward its mean if the density or the pressure is negative at any quadrature point. In the DNS of sphere wakes the limiter was never activated, and at $\Ma=0.3$ the blending factor is zero in every element.

\paragraph{Implementation.}
The solver is implemented in the high-order spectral/$hp$ element framework Nektar \cite{lomtev1998,karniadakis2005}, and all solver operations are accelerated on GPUs. The azimuthal planes are distributed across the GPUs, and the azimuthal derivatives are computed with an inter-GPU all-to-all transpose followed by batched cuFFT transforms. The DNS of sphere wakes runs on four NVIDIA L40S GPUs and the body-free simulations run on two. For the body-free cases, the time and azimuthal averages are accumulated on the GPUs every 10 time steps.

\paragraph{Verification and validation.}
In Appendix~\ref{app:verification}, we verify the cylindrical solver against exact solutions, namely acoustic modes in a rigid circular pipe, viscous heating in azimuthal shear flow, solid-body rotation, and uniform crossflow; the errors in the acoustic frequencies decrease at fourth order with mesh refinement. In Appendix~\ref{app:validation}, we compare the sphere drag, the shedding frequency, and the bow-shock properties with reference data, and we also assess the azimuthal resolution.

\subsection{DNS and body-free simulations}
\label{sec:setup}

\paragraph{DNS of sphere wakes.}
For the DNS of the sphere wake, we use a domain that extends $20D$ upstream, downstream, and radially from the sphere center. The meridional plane is discretized with 14\,936 quadrilateral elements of polynomial degree $P=2$, and we use $N_\theta=64$ azimuthal planes, so that $m_c=21$. The main series fixes $\Rey=1000$ and covers six Mach numbers: $0.3$, $0.5$, $0.8$, $1.2$, $1.35$, and $1.5$. We also perform two additional simulations at $\Rey=5000$, with $\Ma=1.75$ and $2.25$, to test the critical Mach number obtained in \S\ref{sec:map}. These use the same mesh, resolution, and time step. They start from the corresponding steady axisymmetric base flows perturbed by the helical disturbance (both are described in \S\ref{sec:stabmethod}), and they run for $200$ and $160$ time units, respectively. A third simulation at $\Rey=5000$, with $\Ma=0.3$, is used to validate the solver at this Reynolds number (appendix~\ref{sec:valid5000}). At $\Rey=5000$ the boundary layer at $90^\circ$ from the stagnation point is approximately $0.045D$ thick and spans ten elements.

\paragraph{Body-free simulations.}
\label{sec:bf}
The body-free domain extends from $x_0=0.8$ to $x=20$ and radially to $r=20$; it consists of 10\,370 quadrilateral elements with the same polynomial degree and 64 azimuthal planes. The target inlet state consists of axisymmetric profiles of density and streamwise velocity, $\rho_{in}(r)$ and $U_{in}(r)$, a pressure level $p_{in}$, and zero radial and azimuthal velocities. We extract $U_{in}(r)$ from the time- and azimuthally averaged sphere wake at $\Ma=0.3$ and $x=0.8$. Since this profile contains reverse flow near the axis, parts of the inlet remain subsonic or reversed even when the free stream is supersonic. Therefore, we impose the full target state only where the prescribed inflow is supersonic. Elsewhere, we impose the target velocity and temperature but we take the pressure from the interior; the density then follows from the equation of state.

The four cases sharing this inflow velocity are listed in table~\ref{tab:bfcases}. The reference case uses the density and pressure of the $\Ma=0.3$ sphere wake. In case A, we retain the reference velocity and target density but lower the target pressure, reducing the sound speed and raises the outer Mach number to $1.35$. The inlet velocity profile remains fixed, whereas the density adjusts to the interior pressure wherever the inflow is subsonic (see \S\ref{sec:series}). In cases B and C, we also modify the target density using the Crocco--Busemann relation \cite{xu2025} for uniform pressure and unit Prandtl number, that is,
\begin{equation}
\frac{T}{T_\infty}
=1+\frac{\gamma-1}{2}\Ma^2\left(1-\frac{U^2}{U_\infty^2}\right),
\qquad
\frac{\rho}{\rho_\infty}=\frac{T_\infty}{T},
\label{eq:crocco}
\end{equation}
which represents the hot, low-density core that is typical of a supersonic wake. Cases B and C use this density prescription at $\Ma=1.35$ and $1.5$; the corresponding minimum target densities are $0.73$ and $0.69$.

\begin{table}[ht]
\centering
\begin{tabular}{llll}
\toprule
Case & $\Ma$ & Target density & Result \\
\midrule
Reference & 0.3 & $\Ma = 0.3$ sphere wake & three-dimensional shedding \\
A & 1.35 & $\Ma = 0.3$ sphere wake & steady, axisymmetric \\
B & 1.35 & Crocco--Busemann, equation \eqref{eq:crocco} & steady, axisymmetric \\
C & 1.5 & Crocco--Busemann, equation \eqref{eq:crocco} & steady, axisymmetric \\
\bottomrule
\end{tabular}
\caption{Body-free cases sharing the mean inflow velocity profile extracted from the sphere wake at $\Rey=1000$, $\Ma=0.3$, and $x=0.8$. Shedding persists in the reference case, whereas the supersonic cases develop steady axisymmetric wakes.}
\label{tab:bfcases}
\end{table}

Each case is initialized from the inflow profile, with the wake deficit gradually reduced downstream and with a small non-axisymmetric disturbance superimposed.

\subsection{Stability analysis}
\label{sec:stabmethod}

We use a local stability analysis of the wake profiles, steady axisymmetric base flows, and simulations of disturbance growth on these base flows.

\paragraph{Local stability analysis.}
\label{sec:localmethod}
We extend the local stability analysis of Wang \emph{et al.} \cite{wang2026} to compressible axisymmetric flow, using base profiles from simulations with Sutherland viscosity. At each streamwise station $x$, we assume parallel flow with radial profiles of velocity $U(r)$, density $\rho(r)$, and sound speed $a(r)$, where $a^2=\gamma p/\rho$. For disturbances proportional to $\exp[\ii(kx+m\theta-\omega t)]$, the pressure amplitude $\hat p(r)$ satisfies the compressible Rayleigh equation \cite{michalke1984,monkewitz1988b},
\begin{equation}
\hat p''+\left[\frac{1}{r}-\frac{\rho'}{\rho}-\frac{2kU'}{kU-\omega}\right]\hat p'
+\left[\frac{(kU-\omega)^2}{a^2}-k^2-\frac{m^2}{r^2}\right]\hat p=0,
\label{eq:rayleigh}
\end{equation}
where primes denote $\dd/\dd r$, $k$ and $m$ are the streamwise and azimuthal wavenumbers, respectively, and $\omega$ is the frequency. This equation is derived from the linearized Euler equations for parallel flow with uniform mean pressure. We seek solutions that are regular on the axis and decay at large radius.

We focus on the first azimuthal mode, $m=1$, the constant-phase surfaces of which, $kx+\theta=\mathrm{const}$, form helices. This mode permits a nonzero transverse velocity on the axis, and it is the mode associated with shedding behind axisymmetric bodies \cite{monkewitz1988}. The modes $m=\pm1$ have identical growth rates since equation~\eqref{eq:rayleigh} depends only on $m^2$. Their superposition with equal amplitudes produces an oscillation in a fixed plane, which is consistent with hairpin shedding.

Local absolute instability is determined by the absolute frequency $\omega_0$, which is evaluated at a saddle point of the dispersion relation, $\dd\omega/\dd k=0$, that satisfies the pinch criterion for the spatial branches \cite{briggs1964,huerre1990}. If the absolute growth rate $\omega_{0,i}=\mathrm{Im}(\omega_0)$ is positive, then disturbances grow at a fixed station and the profile is absolutely unstable. If $\omega_{0,i}<0$, disturbances decay at a fixed station, although they may still amplify downstream in a convectively unstable wake.

Velocity, density, and sound speed enter equation~\eqref{eq:rayleigh} separately, allowing us to examine their effects one at a time. In particular, at fixed $U(r)$ and $\rho(r)$ the Mach number enters only through $a(r)$. Taking $a\to\infty$ removes the compressibility of the disturbance, whereas setting $\rho'=0$ removes the density-gradient term. We use these limits in \S\ref{sec:decomp} to quantify the corresponding contributions to the growth rate.

\paragraph{Steady axisymmetric base flows.}
\label{sec:basemethod}
To determine how the shedding threshold varies with Reynolds number, we compute steady axisymmetric base flows using the same solver, meridional mesh, and boundary conditions as in the sphere-wake DNS. We use a single azimuthal plane, which restricts the solution to the axisymmetric subspace even when the flow is unstable to non-axisymmetric disturbances. The simulations cover $\Rey=300$, $500$, $1000$, $2000$, $5000$, and $10\,000$, and $\Ma=0.3$, $0.5$, $0.8$, $0.9$, $1.1$, $1.2$, $1.35$, $1.5$, $1.75$, and $2.0$. Each case is integrated to $t=240$, starting from the azimuthal mean of a sphere-wake DNS at a nearby Mach number, with the internal energy rescaled to the target Mach number. The exceptions are the cases at $\Rey=5000$ and $10\,000$, which start from the $\Rey=2000$ base flow at the same Mach number. At these two Reynolds numbers, the axisymmetric flow remains oscillatory at $\Ma=0.8$ and $0.9$; for these four cases, we obtain steady solutions using selective frequency damping \cite{akervik2006} with a damping coefficient of $0.5$ and a filter width of $3$, integrating to $t=370$ or longer. We do not include $\Ma=1$ because the bow wave continues to move upstream, and so a steady state cannot be reached within the domain. For the disturbance-growth simulations, we also compute base flows at $\Rey=5000$ and $\Ma=1.9$, $2.1$, and $2.25$. We then apply the local stability analysis to each base flow. At each Reynolds number, the Mach number of zero peak absolute growth is estimated by linear interpolation between the two cases that bracket it.

\paragraph{Disturbance-growth simulations.}
\label{sec:growthmethod}
The base flows allow two complementary measures of instability. The local stability analysis assumes inviscid, parallel flow at each station, whereas the disturbance-growth simulations retain viscosity and the spatial development of the flow. To measure the growth of the helical mode directly, we extend each base flow to four azimuthal planes, so that the axisymmetric and the $m=\pm1$ modes are retained. We then add a lateral velocity disturbance of the form
\[
10^{-3}U_\infty\exp\!\left[-\frac{(x-1.5)^2+r^2}{0.4^2}\right],
\]
which displaces the near wake to one side, and we integrate for $60$--$120$ time units. As long as the disturbance remains small, its evolution is governed by the linearized equations, and the leading global modes emerge after the initial transient \cite{tuckerman2000,barkley2008}. We extract their growth rates and Strouhal numbers by fitting a sum of complex exponentials to the $m=1$ Fourier coefficient of the streamwise momentum at 50 wake probes over the later part of each run. This gives the leading $m=1$ global modes \cite{natarajan1993} by time integration rather than an eigenvalue solve. Two modes appear in every case: a non-oscillatory mode that deflects the wake and an oscillatory shedding mode with $\St=0.05$--$0.11$. We define $\Ma_c$ as the Mach number at which the growth rate of the shedding mode crosses zero, using linear interpolation between the two nearest cases. These simulations cover $\Rey=300$--$5000$.

\section{Flow past the sphere}
\label{sec:dnsmach}

We first examine how the sphere wake changes with Mach number at $\Rey=1000$. The validation of these simulations is presented in Appendix~\ref{app:validation}; here we only summarize the main results. At $\Ma=0.3$, the drag coefficient is within the published incompressible range. At $\Ma=0.8$ and $1.2$, it differs from the DNS results of Nagata \emph{et al.} \cite{nagata2020} by less than $7\%$ and $1\%$, respectively. In the supersonic cases, the stagnation density agrees with the normal-shock value to within $0.2\%$, and the shape of the bow shock follows Billig's correlation \cite{billig1967}. Also, doubling the number of azimuthal planes at $\Ma=0.3$ changes the drag by $0.3\%$.

In table~\ref{tab:sphere}, we summarize the mean drag coefficient and the length of the recirculation bubble for the six Mach numbers. The drag coefficient increases from $0.475$ at $\Ma=0.3$ to $1.14$ at $\Ma=1.5$, with the largest rise between $\Ma=0.8$ and $1.2$. This increase is mainly due to the pressure drag, since the viscous drag remains between $0.127$ and $0.172$. The recirculation bubble becomes longer up to $\Ma=0.8$, and it is shorter in the three supersonic cases.

\begin{table}[ht]
\centering
\begin{tabular}{@{}lcccc@{}}
\toprule
$\Ma$ & Total drag & Pressure drag & Viscous drag & Bubble length $L_r/D$ \\
\midrule
0.3  & 0.475 & 0.347 & 0.128 & 1.89 \\
0.5  & 0.510 & 0.383 & 0.127 & 2.02 \\
0.8  & 0.696 & 0.563 & 0.133 & 2.48 \\
1.2  & 1.06  & 0.896 & 0.163 & 1.80 \\
1.35 & 1.096 & 0.929 & 0.166 & 1.91 \\
1.5  & 1.141 & 0.969 & 0.172 & 1.90 \\
\bottomrule
\end{tabular}
\caption{Mean drag coefficients and recirculation bubble lengths for the sphere at $\Rey=1000$. The bubble length $L_r$ is measured on the wake axis from the rear of the sphere, $x = 0.5$, to the point where the mean streamwise velocity changes sign. The increase in total drag with Mach number is mainly due to pressure drag.}
\label{tab:sphere}
\end{table}

\begin{figure}[!htbp]
\centering
\begin{tabular}{@{}c@{\hspace{0.02\textwidth}}c@{}}
\includegraphics[width=0.48\textwidth]{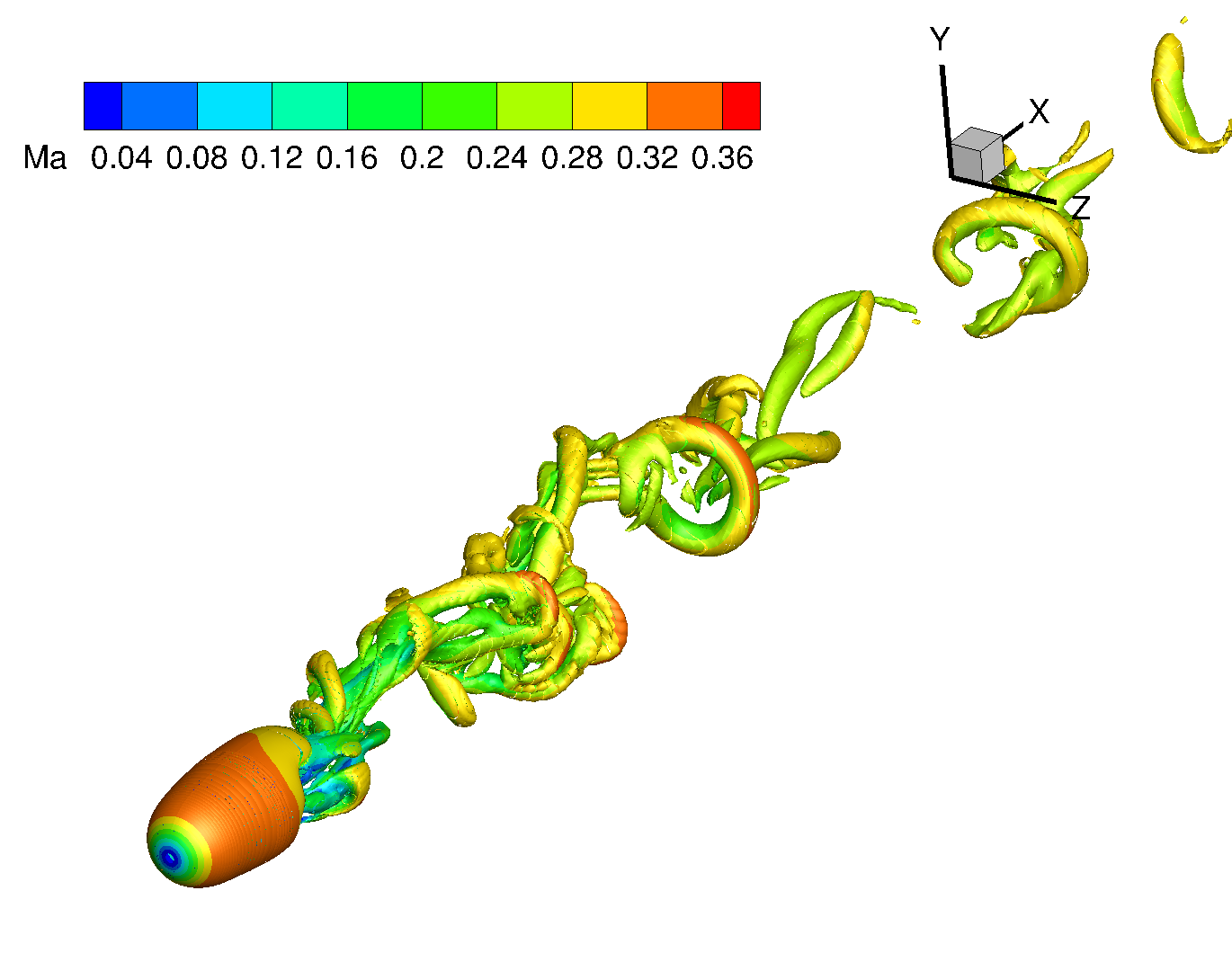} &
\includegraphics[width=0.48\textwidth]{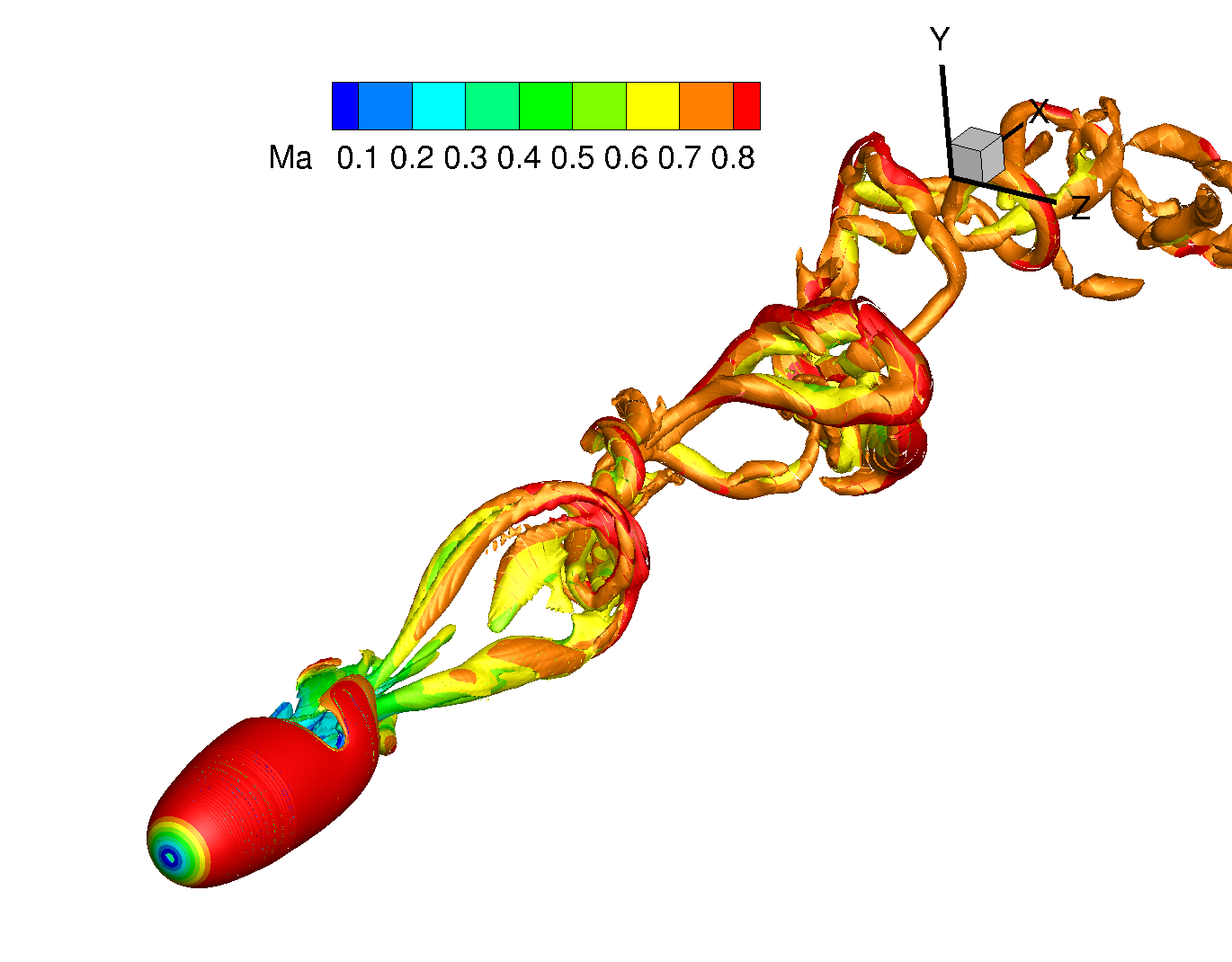} \\
(a) $\Ma = 0.3$ & (b) $\Ma = 0.8$ \\[1ex]
\includegraphics[width=0.48\textwidth]{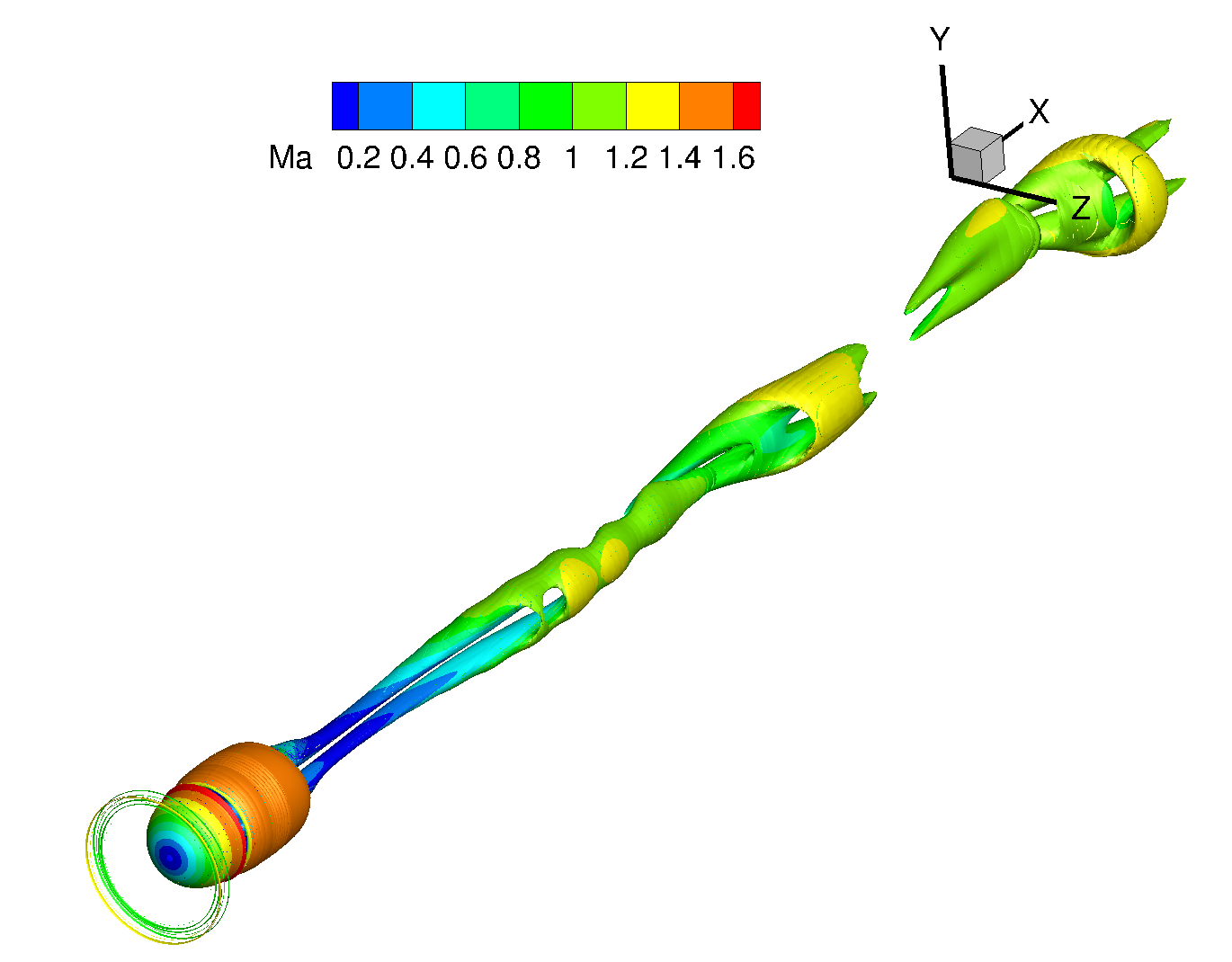} &
\includegraphics[width=0.48\textwidth]{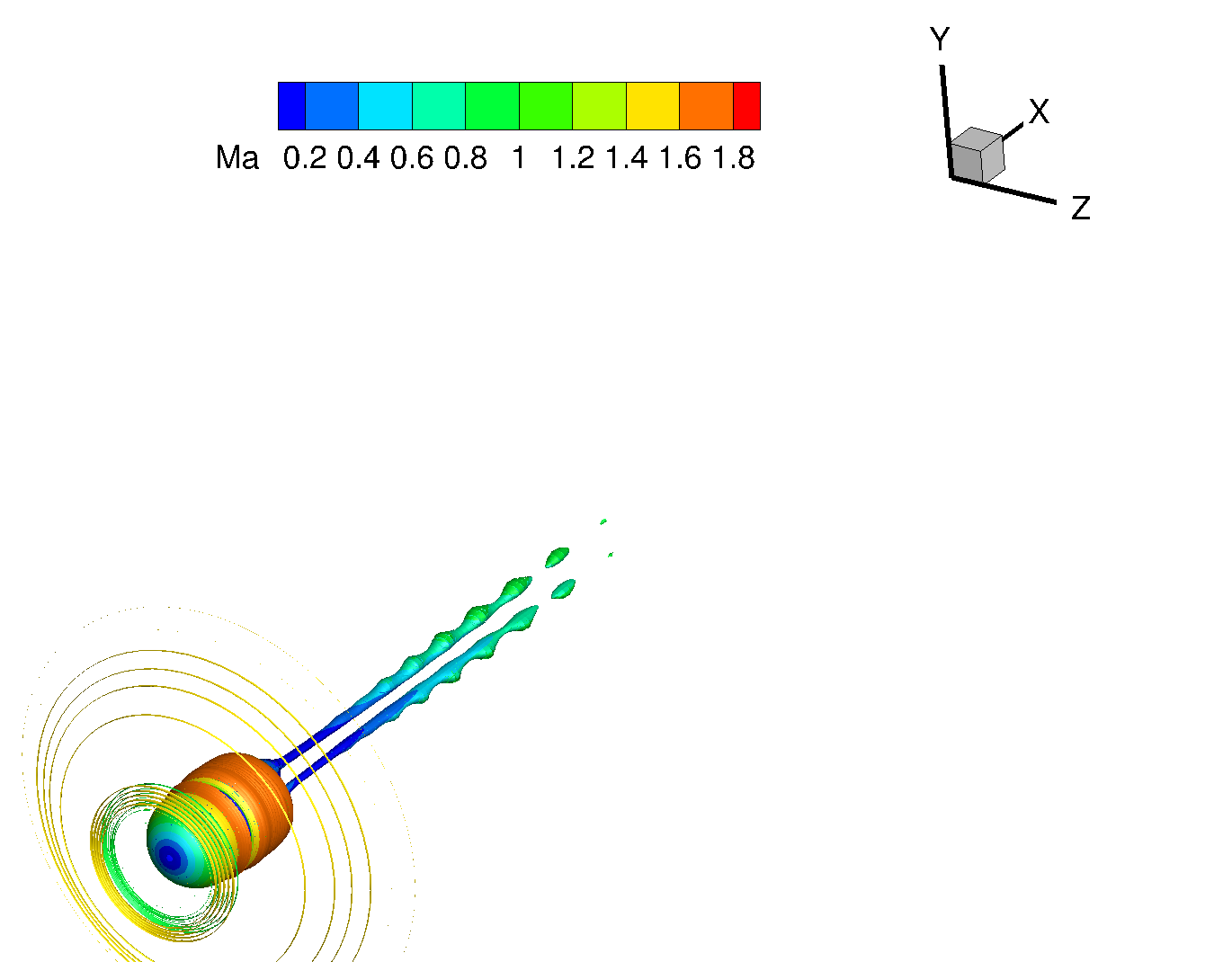} \\
(c) $\Ma = 1.35$ & (d) $\Ma = 1.5$
\end{tabular}
\caption{Vortex structures behind the sphere at $\Rey=1000$ for four Mach numbers, visualized by isosurfaces of $Q=0.1$ in (a,b) and $Q=0.01$ in (c,d), colored by local Mach number. Flow is from lower left to upper right. The rings upstream of the sphere in (c,d) mark the bow shock. Panels (a,b) show hairpin shedding, (c) shows a vortex pair with hairpin loops forming only far downstream, and (d) shows a steady vortex pair.}
\label{fig:sphereQ}
\end{figure}

These mean quantities vary gradually with Mach number; however, the vortex structures change in a more distinct way. In figure~\ref{fig:sphereQ}, we show the vortex structures at four Mach numbers, where we can identify three regimes. In the first regime, hairpin vortices are shed from the near wake. At $\Ma=0.3$, they form close to the sphere (figure~\ref{fig:sphereQ}a), whereas at $\Ma=0.8$ larger loops form farther downstream (figure~\ref{fig:sphereQ}b). Hairpin shedding is also present at $\Ma=0.5$ and $1.2$.

The second regime appears at $\Ma=1.35$. This case was initialized from the shedding wake at $\Ma=1.2$, but it no longer sheds hairpins near the sphere (figure~\ref{fig:sphereQ}c). Instead, two counter-rotating vortices trail the sphere, and the wake preserves a single plane of symmetry. The vortices undulate at $\St=0.13$ and they form hairpin loops approximately $15$--$20$ diameters downstream, while the drag coefficient remains steady at $1.096$.

In the third regime, at $\Ma=1.5$, the counter-rotating vortex pair is steady and it retains a single symmetry plane (figure~\ref{fig:sphereQ}d). Therefore, the formation of hairpins moves downstream between $\Ma=1.2$ and $1.35$, and it disappears between $\Ma=1.35$ and $1.5$.

It is interesting to note that increasing the Mach number reverses the sequence of the incompressible transition. In incompressible flow, increasing the Reynolds number first produces a steady vortex pair and then periodic shedding \cite{natarajan1993,johnson1999,ghidersa2000}. Here, at fixed Reynolds number, increasing the Mach number suppresses the shedding and leaves a steady vortex pair. In the next section, we examine the changes in stability that are responsible for this transition.

\section{Wake stability and the critical Mach number for shedding}
\label{sec:stab}
The transition from near-wake shedding to a steady vortex pair suggests that the instability of the helical mode changes with Mach number. In this section, we examine this connection first in the mean DNS wakes, and then we use steady base flows and disturbance-growth simulations in order to determine the critical Mach number at different Reynolds numbers.
\subsection{Local stability of the mean sphere wakes}

\begin{figure}[!htbp]
\centering
\includegraphics[width=0.7\textwidth]{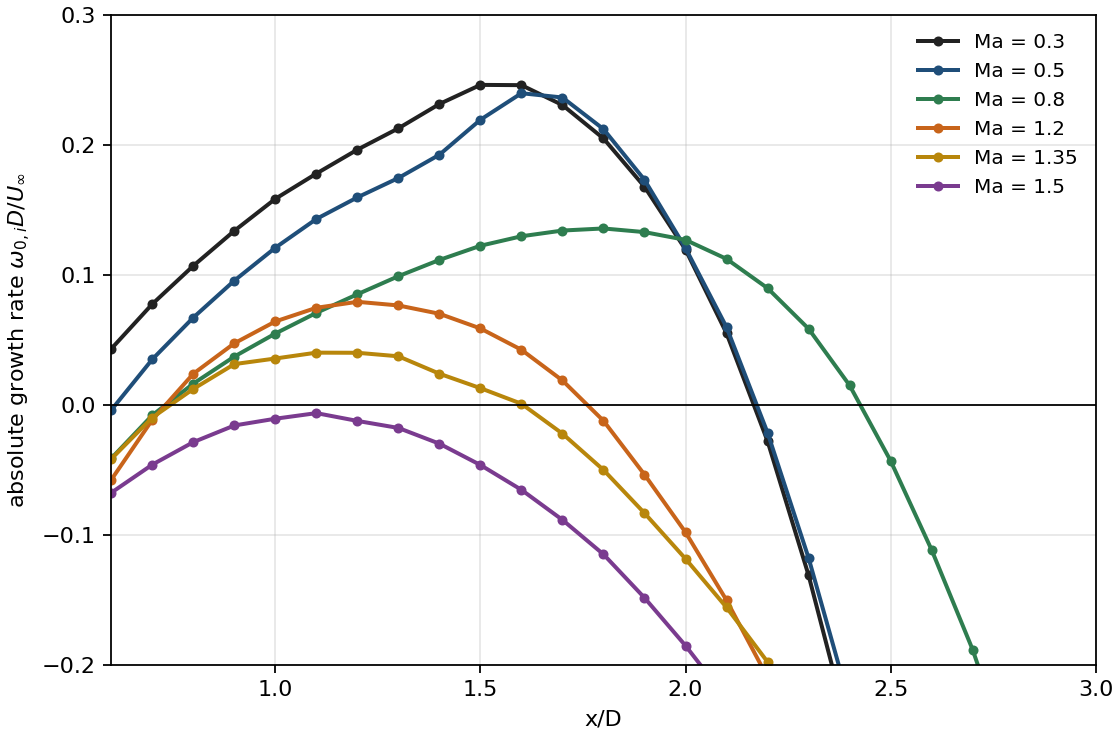}
\caption{Absolute growth rate of the helical mode ($m=1$) along the mean sphere wakes at $\Rey=1000$. Positive values indicate local absolute instability. The absolutely unstable region contracts as Mach number increases and disappears at $\Ma=1.5$.}
\label{fig:growthx}
\end{figure}

We start by applying the local stability analysis to the time- and azimuthally averaged sphere wakes. In figure~\ref{fig:growthx}, we plot the absolute growth rate of the helical mode along the wake. As Mach number increases, the absolutely unstable region contracts and its peak growth rate decreases. At $\Ma=0.3$ this region extends from $x=0.6$ to $2.2$, with a peak of $0.246$ at $x=1.5$. The peak drops to $0.240$, $0.136$, and $0.079$ at $\Ma=0.5$, $0.8$, and $1.2$, respectively. At $\Ma=1.35$ it is $0.040$, and the unstable region is less than one diameter long. At $\Ma=1.5$ the peak is $-0.006$, that is, no station is absolutely unstable.

These trends are in agreement with the regimes described in \S\ref{sec:dnsmach}. The peak absolute growth rate is largest when hairpins are shed in the near wake; it is weakly positive at $\Ma=1.35$, where loops form only far downstream; and it is negative at $\Ma=1.5$, where the wake is steady.

\subsection{Critical Mach number as a function of Reynolds number}
\label{sec:map}

\begin{figure}[!htbp]
\centering
\includegraphics[width=0.75\textwidth]{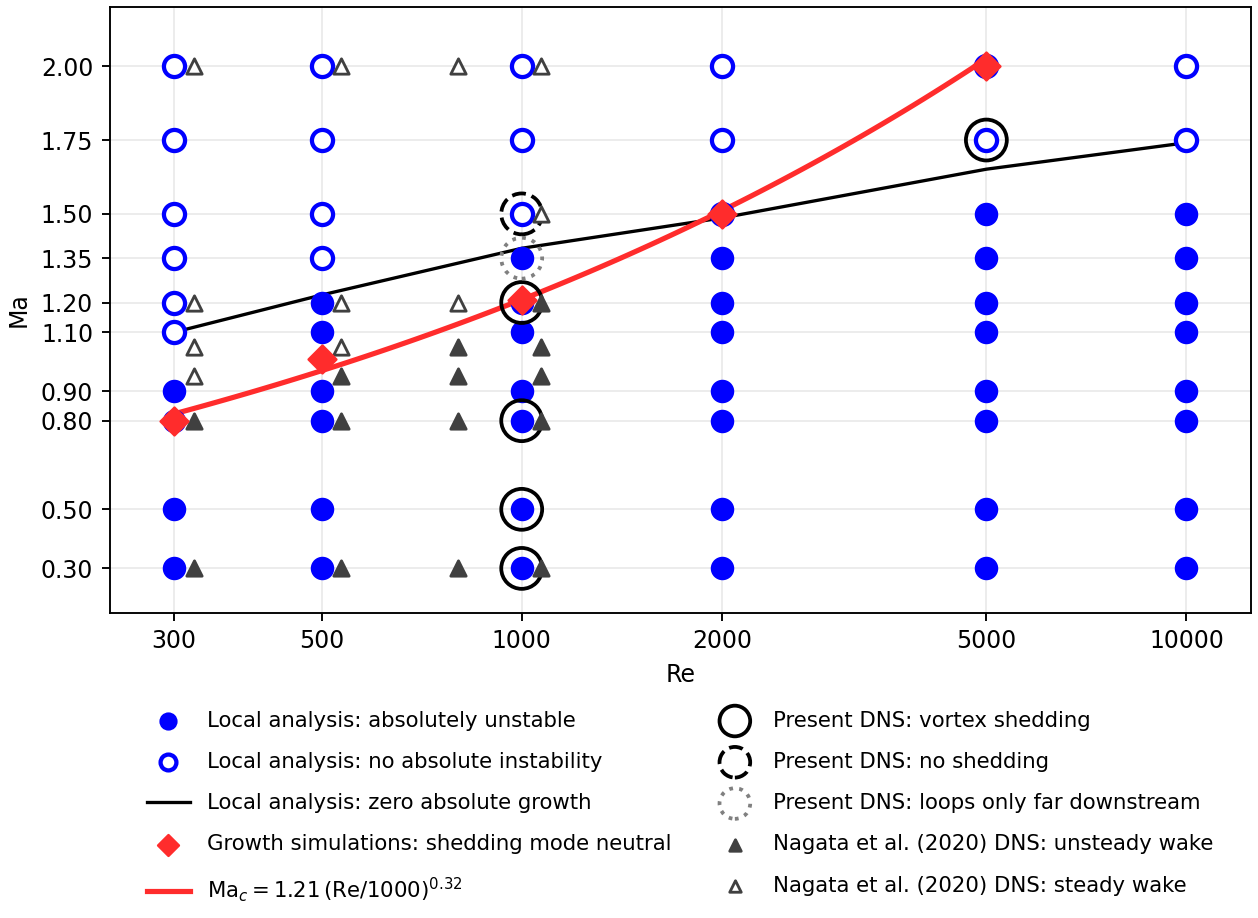}
\caption{Critical Mach number for near-wake shedding in the $(\Rey,\Ma)$ plane. Filled and open circles indicate positive and nonpositive peak local absolute growth rates of the helical mode, respectively; the thin line marks zero growth. Diamonds denote neutral shedding modes from the disturbance-growth simulations, and the thick line shows the fit in equation~\eqref{eq:mac}. Rings denote the present DNS. Triangles show the simulations of Nagata \emph{et al.} \cite{nagata2020}, shifted slightly to the right for clarity, with filled and open symbols indicating unsteady and steady wakes. The critical Mach number increases with Reynolds number, and the fitted curve separates cases with and without near-wake shedding.}
\label{fig:map}
\end{figure}

To determine how the shedding threshold varies with Reynolds number, we compare two thresholds based on the steady axisymmetric flows of \S\ref{sec:basemethod}, namely the zero crossing of the peak local absolute growth rate (see table~\ref{tab:map}) and the zero crossing of the growth rate of the shedding mode in the disturbance-growth simulations (see \S\ref{sec:growthmethod}). Both thresholds are plotted in the $(\Rey,\Ma)$ plane in figure~\ref{fig:map}.

\begin{table}[ht]
\centering
\begin{tabular}{lrrrrrr}
\toprule
 & \multicolumn{6}{c}{$\Rey$} \\
\cmidrule(l){2-7}
$\Ma$ & 300 & 500 & 1000 & 2000 & 5000 & 10\,000 \\
\midrule
0.3  & $+0.225$ & $+0.304$ & $+0.369$ & $+0.383$ & $+0.405$ & $+0.458$ \\
0.5  & $+0.202$ & $+0.265$ & $+0.297$ & $+0.303$ & $+0.319$ & $+0.340$ \\
0.8  & $+0.146$ & $+0.187$ & $+0.197$ & $+0.208$ & $+0.249$ & $+0.269$ \\
0.9  & $+0.123$ & $+0.158$ & $+0.172$ & $+0.181$ & $+0.227$ & $+0.252$ \\
1.1  & $0.000$  & $+0.055$ & $+0.097$ & $+0.115$ & $+0.152$ & $+0.208$ \\
1.2  & $-0.049$ & $+0.010$ & $+0.060$ & $+0.083$ & $+0.114$ & $+0.158$ \\
1.35 & $-0.116$ & $-0.049$ & $+0.011$ & $+0.036$ & $+0.070$ & $+0.099$ \\
1.5  & $-0.154$ & $-0.104$ & $-0.037$ & $-0.004$ & $+0.033$ & $+0.058$ \\
1.75 & $-0.215$ & $-0.160$ & $-0.104$ & $-0.056$ & $-0.021$ & $-0.002$ \\
2.0  & $-0.267$ & $-0.204$ & $-0.143$ & $-0.102$ & $-0.064$ & $-0.044$ \\
\midrule
$\Ma$ at zero growth & 1.10 & 1.23 & 1.38 & 1.49 & 1.65 & 1.74 \\
\bottomrule
\end{tabular}
\caption{Peak local absolute growth rate $\omega_{0,i}$ of the helical mode ($m=1$) in steady axisymmetric sphere wakes at ten Mach numbers and six Reynolds numbers. The final row gives the Mach number at which the peak crosses zero, estimated by linear interpolation. Growth rates decrease with Mach number at each Reynolds number and increase with Reynolds number at each Mach number.}
\label{tab:map}
\end{table}

We first consider the local threshold. The peak absolute growth rate decreases monotonically with Mach number at each Reynolds number, and it increases with Reynolds number at each Mach number. As a result, its zero crossing shifts from $\Ma=1.10$ at $\Rey=300$ to $\Ma=1.74$ at $\Rey=10\,000$.

The second threshold is obtained from the disturbance-growth simulations, in which we track the oscillatory helical mode on the full base flow. In table~\ref{tab:growth}, we list the growth rates that we use to locate the neutral point at each Reynolds number. For example, at $\Rey=5000$ the growth rate decreases from $+0.130$ at $\Ma=1.5$ to $+0.064$ at $1.75$, $+0.025$ at $1.9$, $0.00$ at $2.0$, $-0.03$ at $2.1$, and $-0.068$ at $2.25$.

\begin{table}[ht]
\centering
\begin{tabular}{rccccc}
\toprule
 & \multicolumn{2}{c}{Case below $\Ma_c$} & \multicolumn{2}{c}{Case above $\Ma_c$} & \\
\cmidrule(lr){2-3}\cmidrule(lr){4-5}
$\Rey$ & $\Ma$ & Growth rate & $\Ma$ & Growth rate & $\Ma_c$ \\
\midrule
300  & 0.8  & $+0.005$ & 1.1  & $<0$     & 0.80 \\
500  & 0.9  & $+0.123$ & 1.1  & $-0.09$  & 1.01 \\
1000 & 1.2  & $+0.004$ & 1.35 & $-0.095$ & 1.21 \\
2000 & 1.35 & $+0.07$  & 1.75 & $-0.116$ & 1.50 \\
5000 & 1.9  & $+0.025$ & 2.1  & $-0.03$  & 2.00 \\
\bottomrule
\end{tabular}
\caption{Shedding-mode growth rates from disturbance-growth simulations on steady axisymmetric base flows. At each Reynolds number, the two cases bracket zero growth, and $\Ma_c$ is estimated by linear interpolation. At $\Rey=300$, the nearly neutral case at $\Ma=0.8$ gives $\Ma_c$ directly.}
\label{tab:growth}
\end{table}

To describe the dependence of this second threshold on Reynolds number, we fit the five critical Mach numbers obtained from the disturbance-growth simulations with the power law
\begin{equation}
\Ma_c(\Rey)=1.21\left(\frac{\Rey}{1000}\right)^{0.32},
\qquad 300\le\Rey\le5000.
\label{eq:mac}
\end{equation}
The fit matches all five estimates to within approximately $0.04$, and it describes the suppression of the near-wake shedding mode as the Mach number increases. Next, we assess the fit against three sets of three-dimensional simulations.

The first set consists of the DNS at $\Rey=1000$ (see \S\ref{sec:dnsmach}), for which equation~\eqref{eq:mac} predicts $\Ma_c=1.21$. Indeed, hairpins are shed at $\Ma=0.3$, $0.5$, $0.8$, and $1.2$, whereas at $\Ma=1.35$ and $1.5$ the near wake retains two counter-rotating vortices without hairpin shedding. The non-oscillatory mode associated with this vortex pair has growth rates of $0.083$ and $0.020$, respectively. At $\Ma=1.35$ the vortex pair undulates at $\St=0.13$ and forms loops far downstream. This undulation develops on the vortex-pair wake, and it disappears between $\Ma=1.35$ and $1.5$, where the peak absolute growth rate of the mean wake also changes sign.

The second set consists of two simulations at $\Rey=5000$, one on each side of the fitted critical Mach number, which test the fit at the highest Reynolds number that we consider; these are discussed separately in \S\ref{sec:re5000}.

The third set consists of the simulations of Nagata \emph{et al.} \cite{nagata2020} over $\Rey=300$--$1000$ (triangles in figure~\ref{fig:map}). At $\Rey=300$, $500$, $750$, and $1000$, their last unsteady cases are at $\Ma=0.8$, $0.95$, $1.05$, and $1.2$, respectively, and their first steady cases are at $\Ma=0.95$, $1.05$, $1.2$, and $1.5$. Equation~\eqref{eq:mac} predicts $\Ma_c=0.83$, $0.97$, $1.10$, and $1.21$, and so each prediction lies within the corresponding interval.

An additional comparison can be made with the global stability analysis of Sansica \emph{et al.} \cite{sansica2018}, which covers $\Rey=200$--$370$ and $\Ma\le1.2$, and thus overlaps with our results at the lowest Reynolds numbers. At $\Rey=300$ and $320$, they find a growing oscillatory mode at $\Ma=0.6$ but not at $\Ma=0.9$; our fitted thresholds, $\Ma_c=0.83$ and $0.84$, lie within this interval. At $\Rey=345$ and $370$, their mode is still unstable at $\Ma=0.9$ and it is stable at $\Ma=1.2$, whereas our fit gives $0.86$ and $0.88$, at most $0.04$ below their interval, comparable to the fit accuracy. Also, their oscillatory mode at $\Ma=0.9$ has $\St\approx0.087$, which is close to $\St=0.085$ for our neutral shedding mode at $\Rey=300$. However, they analyze the steady vortex-pair wake, whereas our disturbance-growth simulations use an axisymmetric base flow.

We now compare the two thresholds. Both increase with Reynolds number, but the local threshold rises more slowly. They almost coincide at $\Rey=2000$, that is, $1.49$ from the local stability analysis and $1.50$ from the disturbance-growth simulations. The local threshold is higher at lower Reynolds numbers and lower at $\Rey=5000$. We use the threshold from the disturbance-growth simulations to define the critical Mach number $\Ma_c$, because these simulations retain viscosity and the full spatial variation of the base flow. The local stability analysis, on the other hand, assumes inviscid, parallel flow; however, it allows us to vary the velocity, density, and sound speed independently, which allows the comparisons in \S\ref{sec:sweep} and \S\ref{sec:decomp}.

\subsection{DNS of sphere wake at \texorpdfstring{$\Rey = 5000$}{Re = 5000}}
\label{sec:re5000}

To examine the fit at the upper end of its range, we now turn to $\Rey=5000$, where equation~\eqref{eq:mac} predicts $\Ma_c\approx2.0$. We test this threshold with three-dimensional simulations at $\Ma=1.75$ and $2.25$. For these two Mach numbers, the disturbance-growth simulations give shedding-mode growth rates of $+0.064$ and $-0.068$, respectively, and so we expect shedding in the first case but not in the second.

\begin{figure}[!htbp]
\centering
\includegraphics[width=0.65\textwidth]{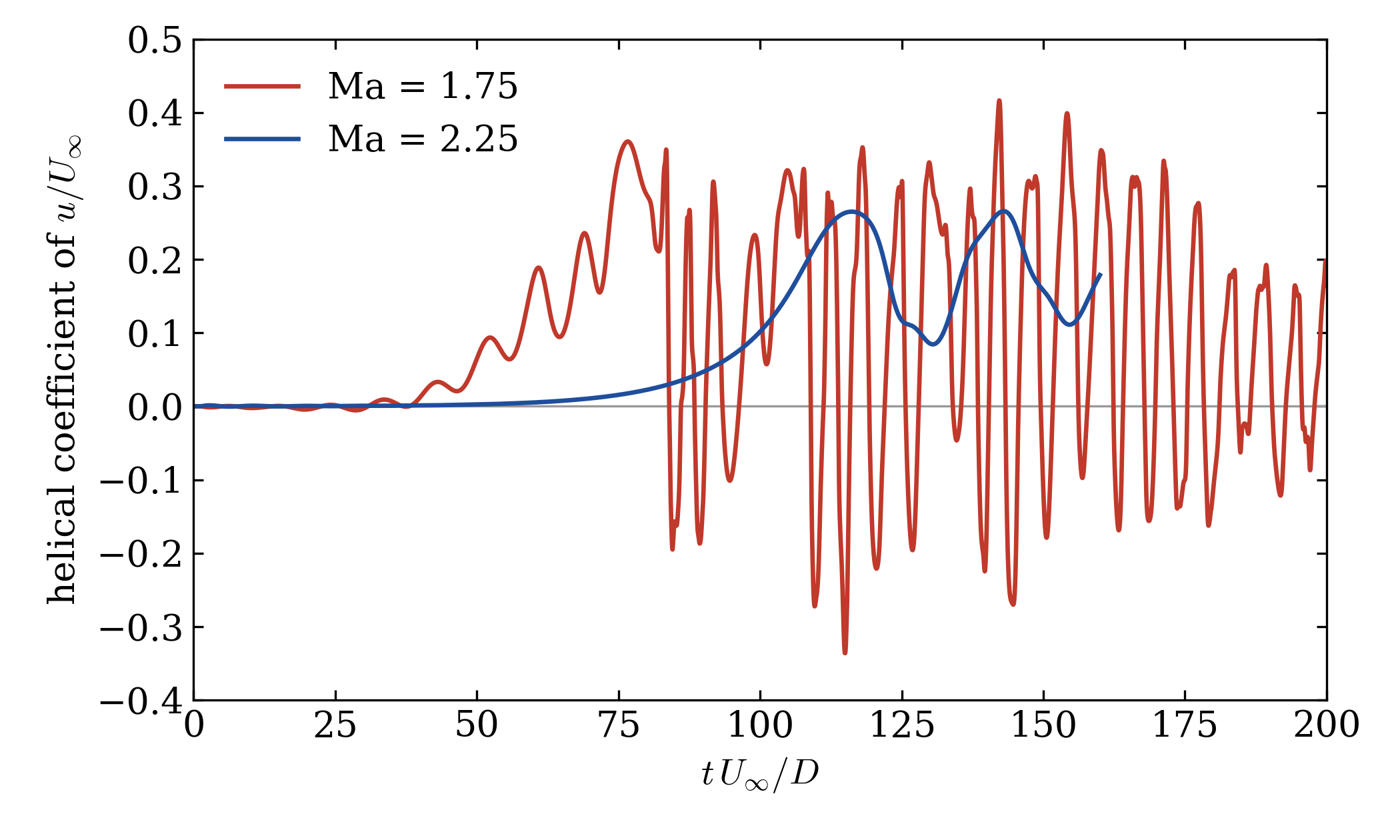}
\caption{Time histories of the helical ($m=1$) Fourier coefficient of streamwise velocity at $x=3$ and $r=0.3$ for the two $\Rey=5000$ simulations, projected onto the plane of the initial disturbance. At $\Ma=1.75$, the disturbance oscillates and changes sign; at $\Ma=2.25$, it initially grows without oscillation, producing a sideways wake deflection.}
\label{fig:re5000hist}
\end{figure}

To track the helical disturbance, we use the $m=1$ Fourier coefficient of the streamwise velocity at $x=3$ and $r=0.3$, projected onto the plane of the initial disturbance; its time history is plotted in figure~\ref{fig:re5000hist}.

\begin{figure}[!htbp]
\centering
\begin{tabular}{@{}c@{\hspace{0.02\textwidth}}c@{}}
\includegraphics[width=0.48\textwidth]{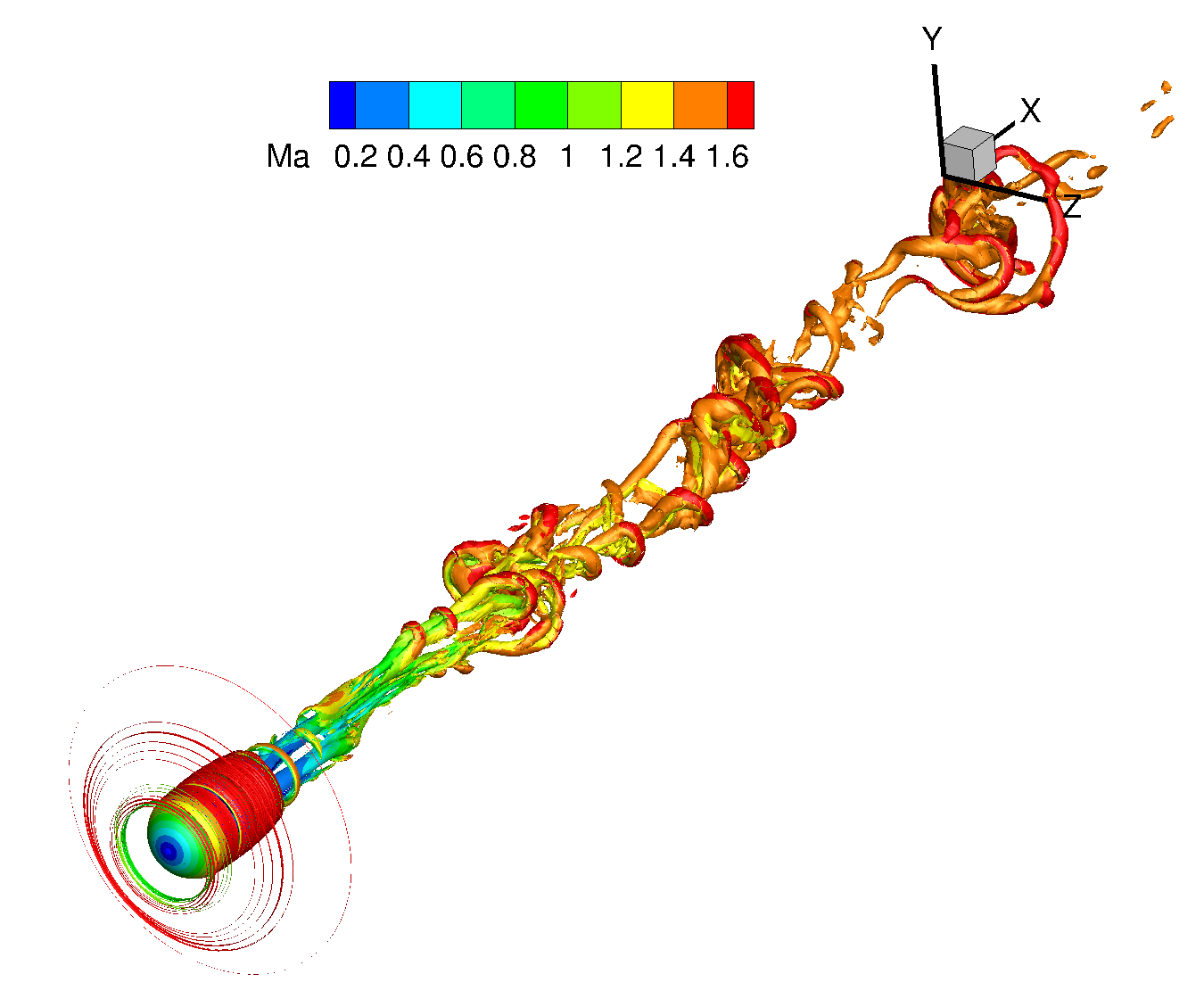} &
\includegraphics[width=0.48\textwidth]{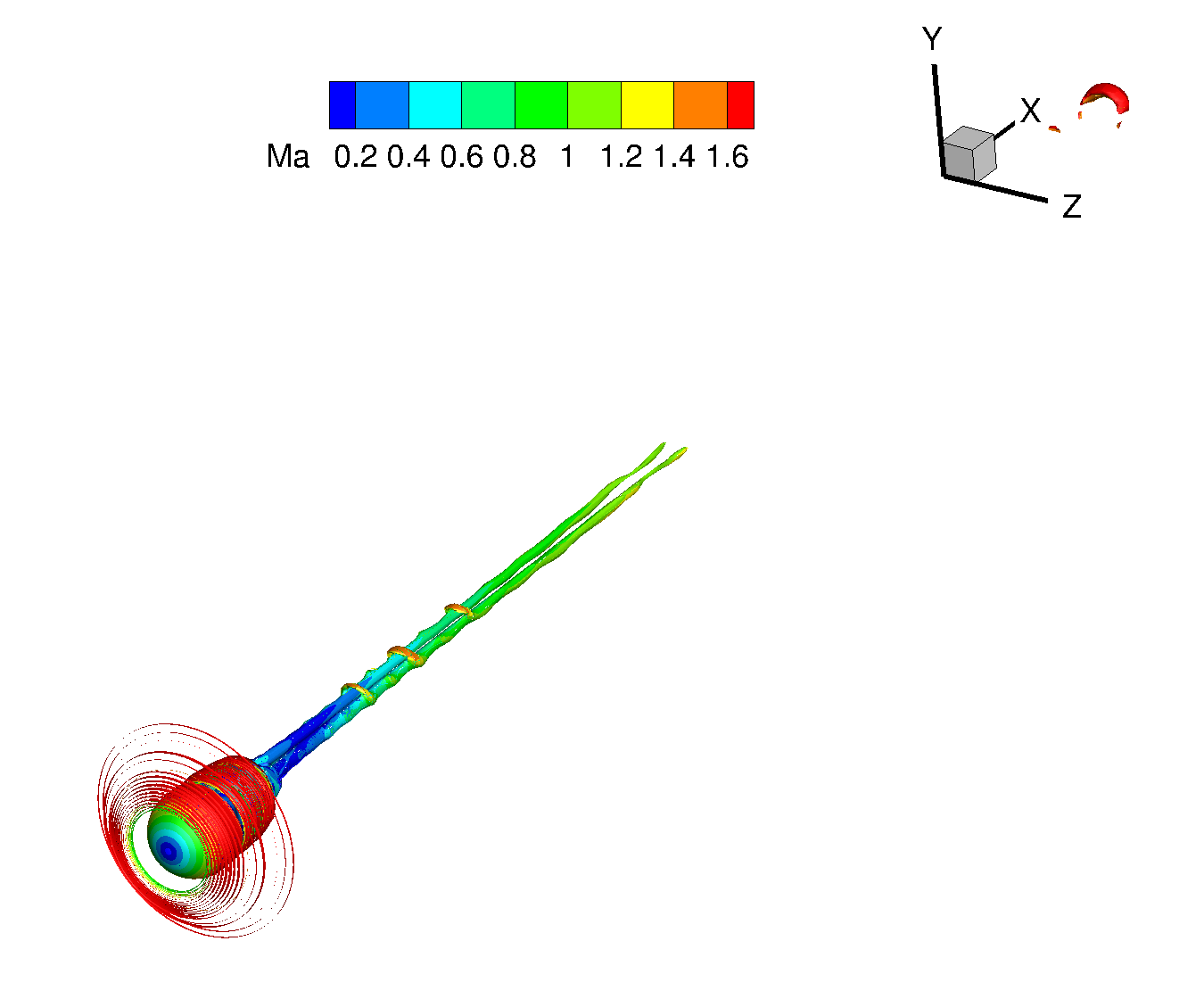} \\
(a) $\Ma = 1.75$ & (b) $\Ma = 2.25$
\end{tabular}
\caption{Vortex structures behind the sphere at $\Rey=5000$, below and above the fitted shedding threshold $\Ma_c\approx2.0$. Isosurfaces of $Q=0.1$ are colored by local Mach number. Flow is from lower left to upper right, and the upstream rings mark the bow shock. Hairpins shed at $\Ma=1.75$, whereas at $\Ma=2.25$ a streamwise vortex pair persists without near-wake shedding.}
\label{fig:re5000q}
\end{figure}

At $\Ma=1.75$, the coefficient grows while it oscillates with a period of approximately $8$ time units ($\St\approx0.12$) until $t\approx80$. Subsequently, it changes sign repeatedly as shedding develops, with cycles of $5$--$7$ time units and $5.8$ on average ($\St\approx0.17$). The oscillation persists to the end of the run, with the coefficient varying between about $-0.3$ and $0.4$. Hairpin loops form $5$--$20$ diameters downstream of the sphere (figure~\ref{fig:re5000q}a). The drag coefficient is $1.02$, of which $0.95$ is the pressure contribution.

At $\Ma=2.25$, on the other hand, the coefficient initially grows without oscillation and it never changes sign. Its growth rate is $0.073$ at all probes between $x=1$ and $5$, which identifies it as the non-oscillatory mode described in \S\ref{sec:growthmethod}. This mode deflects the wake, and it corresponds to the regular bifurcation that produces a steady streamwise vortex pair before shedding begins \cite{johnson1999,sansica2018}. The coefficient subsequently saturates near $0.2$ and varies slowly with a period of approximately $27$ time units, similarly to what we observed at $\Rey=1000$ for $\Ma=1.35$ and $1.5$. The wake consists of two streamwise vortices that extend from the sphere, with no hairpin loops in the near wake (figure~\ref{fig:re5000q}b). Weak arc-shaped vortices form farther downstream, as at $\Rey=1000$ and $\Ma=1.35$. The drag coefficient is $1.04$, of which $0.96$ is the pressure contribution.

\begin{figure}[!htbp]
\centering
\includegraphics[width=0.65\textwidth]{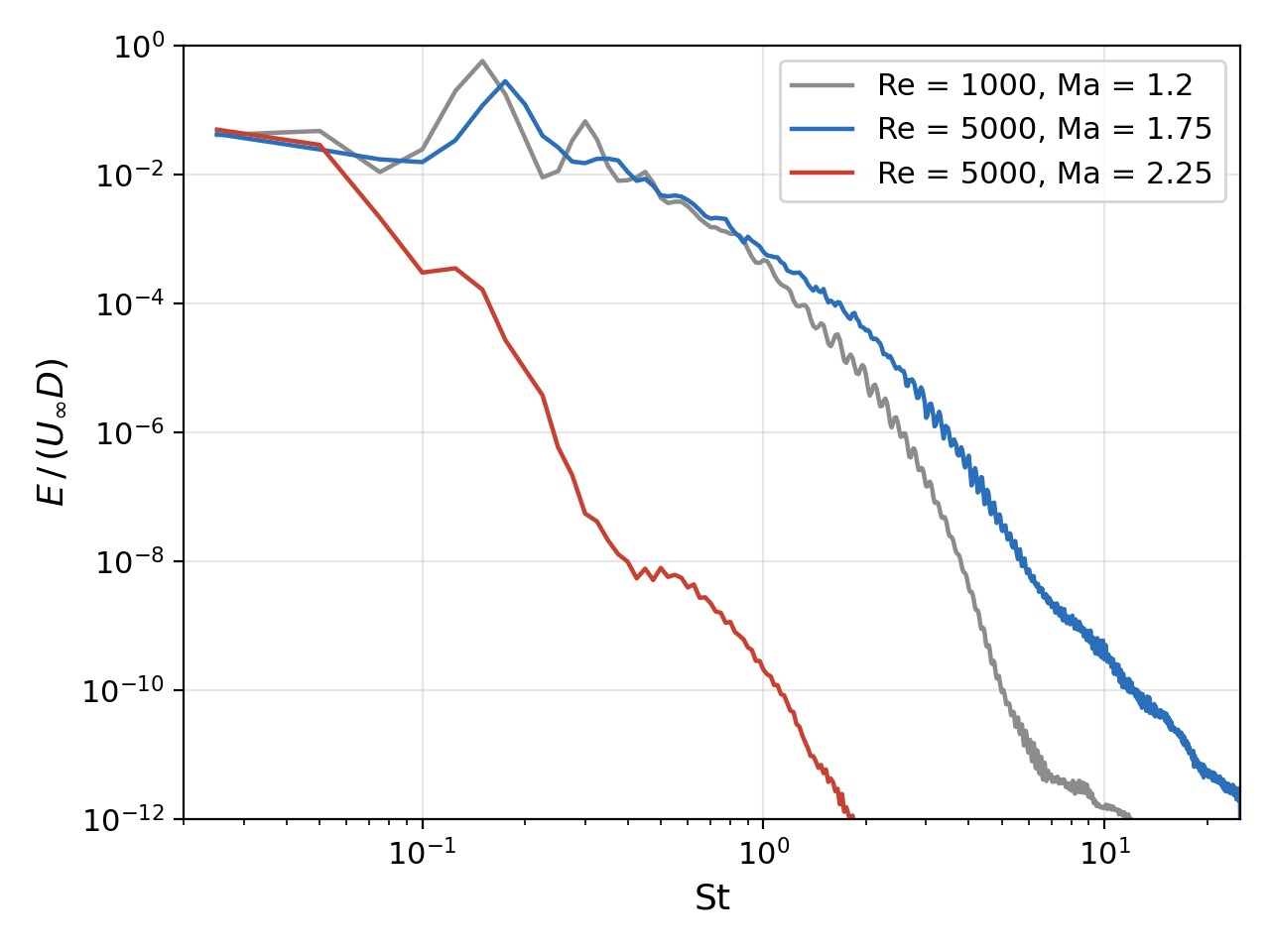}
\caption{Velocity-fluctuation spectra at $x=3$ and $r=0.3$ for the two $\Rey=5000$ simulations, averaged over azimuthal planes. The $\Rey=1000$, $\Ma=1.2$ case is shown for reference. At $\Ma=1.75$, the spectrum contains a shedding band and a broad range of higher frequencies; both are absent at $\Ma=2.25$.}
\label{fig:re5000spec}
\end{figure}

The spectra of the velocity fluctuations at the same point, plotted in figure~\ref{fig:re5000spec}, confirm the difference between the two cases. At $\Ma = 1.75$ the spectrum is broadband up to $\St \approx 2$, with a maximum at $\St \approx 0.17$, which is the shedding frequency obtained from the time history, whereas at $\Ma = 2.25$ the energy is confined to $\St < 0.05$ and it is at least two orders of magnitude lower for $\St > 0.1$. Therefore, the two simulations bracket the critical Mach number given by equation~\eqref{eq:mac}.

\subsection{Local stability analysis with a fixed velocity profile}
\label{sec:sweep}

\begin{figure}[!htbp]
\centering
\includegraphics[width=0.7\textwidth]{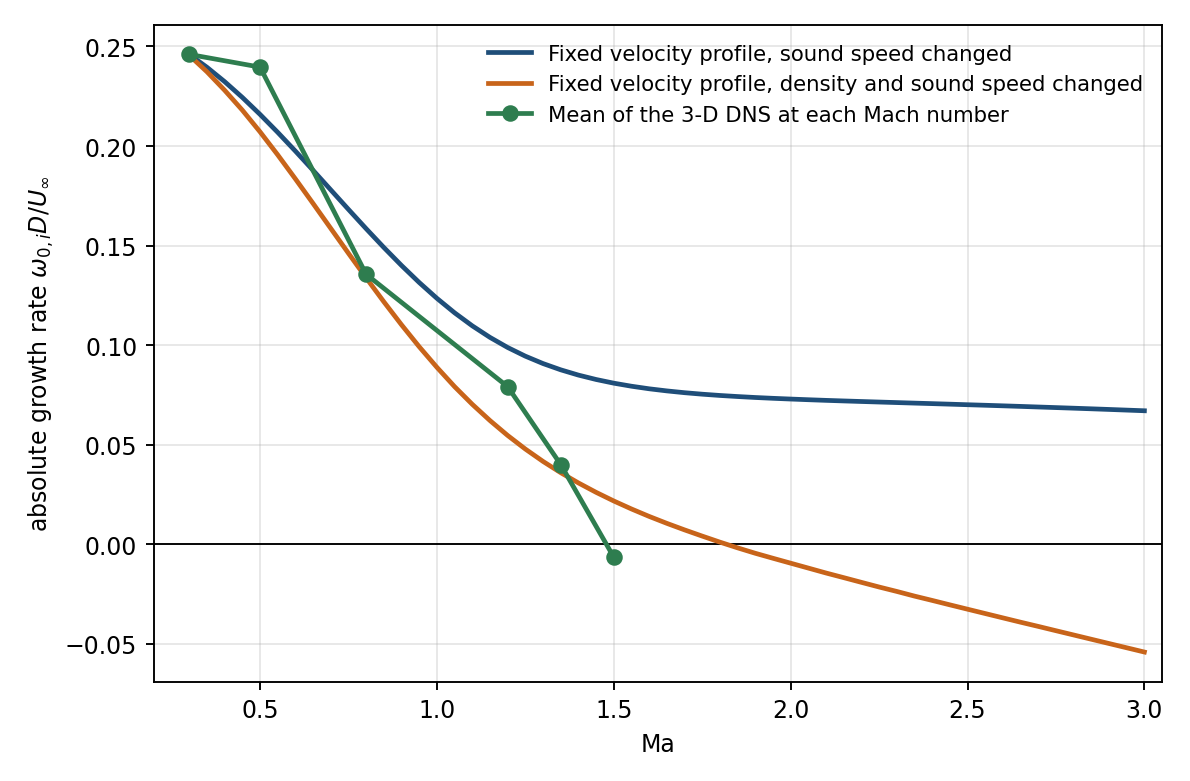}
\caption{Absolute growth rate of the helical mode versus Mach number, with the mean velocity profile fixed to that of the sphere wake at $\Rey=1000$, $\Ma=0.3$, and $x=1.5$. One curve varies only sound speed; the other also varies density according to equation~\eqref{eq:crocco}. Symbols show the peak growth rates of the mean sphere wakes at each Mach number. Lower sound speed accounts for most of the reduction, with a smaller additional contribution from reduced wake-core density.}
\label{fig:sweep}
\end{figure}

The three-dimensional simulations support the fitted shedding threshold, but do not explain why shedding stops: the velocity, density, and sound speed all change together as the Mach number increases in the sphere wake. We can separate these effects in the local stability calculation because the three profiles enter equation~\eqref{eq:rayleigh} independently. We fix the mean velocity profile of the $\Ma=0.3$ sphere wake at $x=1.5$, where the absolute growth is strongest, and we vary the Mach number from $0.3$ to $3$ by lowering the sound speed; the results are shown in figure~\ref{fig:sweep}. We consider two prescriptions for the density, namely the fixed density of the $\Ma=0.3$ wake and the Crocco--Busemann relation of equation~\eqref{eq:crocco}, which reduces the core density as the Mach number increases.

With the density fixed, the growth rate drops from $0.25$ to $0.09$ at $\Ma=1.35$ and then it levels off; it is still positive, at $0.07$, at $\Ma=3$. With the Crocco--Busemann density, it decreases more rapidly, reaching $0.04$ at $\Ma=1.35$ and $0.02$ at $\Ma=1.5$, and it crosses zero at $\Ma\approx1.8$. Lower sound speed accounts for most of the reduction. The additional decrease in core density brings the growth rate below zero. Up to $\Ma=1.35$, the Crocco--Busemann curve also follows the growth rates computed from the sphere wakes at each Mach number.

The local stability analysis predicts that a fixed low-Mach-number velocity profile can lose its absolute instability under supersonic conditions. In the next section, we test the corresponding effect on shedding using body-free simulations, in which we prescribe a low-Mach-number wake velocity profile at the inlet and we vary the sound speed and the target density.

\section{Body-free simulations}
\label{sec:bfres}
The stability calculation with a fixed velocity profile isolates the effect of compressibility within a local model. We now test its consequences in spatially developing body-free wakes. First, we establish that a steady mean inflow sustains shedding at low Mach number, and then we increase the Mach number while keeping the prescribed inflow velocity fixed.

\subsection{Three-dimensional shedding without the sphere}

To establish the low-Mach-number reference, we compare the body-free and the sphere wakes at $\Ma=0.3$ and $0.5$. Each body-free simulation uses as inflow the mean sphere-wake profile at the corresponding Mach number and $x=0.8$. In both cases, the body-free wake sustains vortex shedding without the sphere. At $\Ma=0.3$, the averaging intervals are $116$ time units for the sphere wake and $137$ for the body-free wake.

\begin{figure}[!htbp]
\centering
\begin{tabular}{@{}c@{\hspace{0.02\textwidth}}c@{}}
\includegraphics[width=0.48\textwidth]{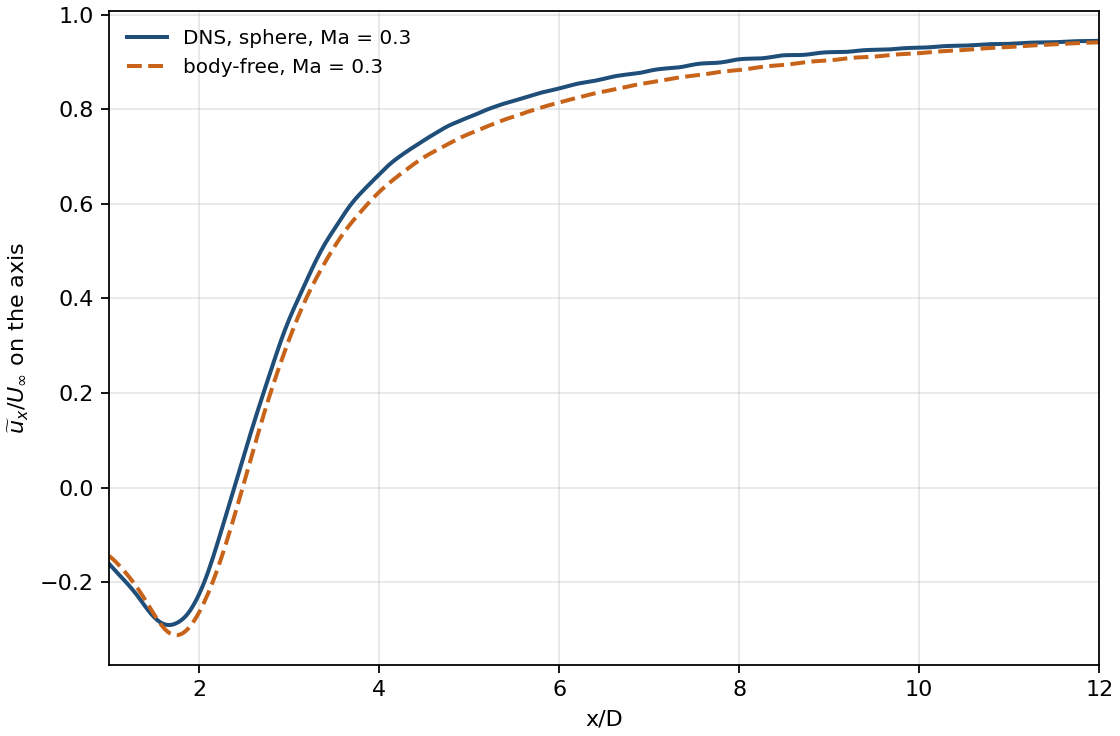} &
\includegraphics[width=0.48\textwidth]{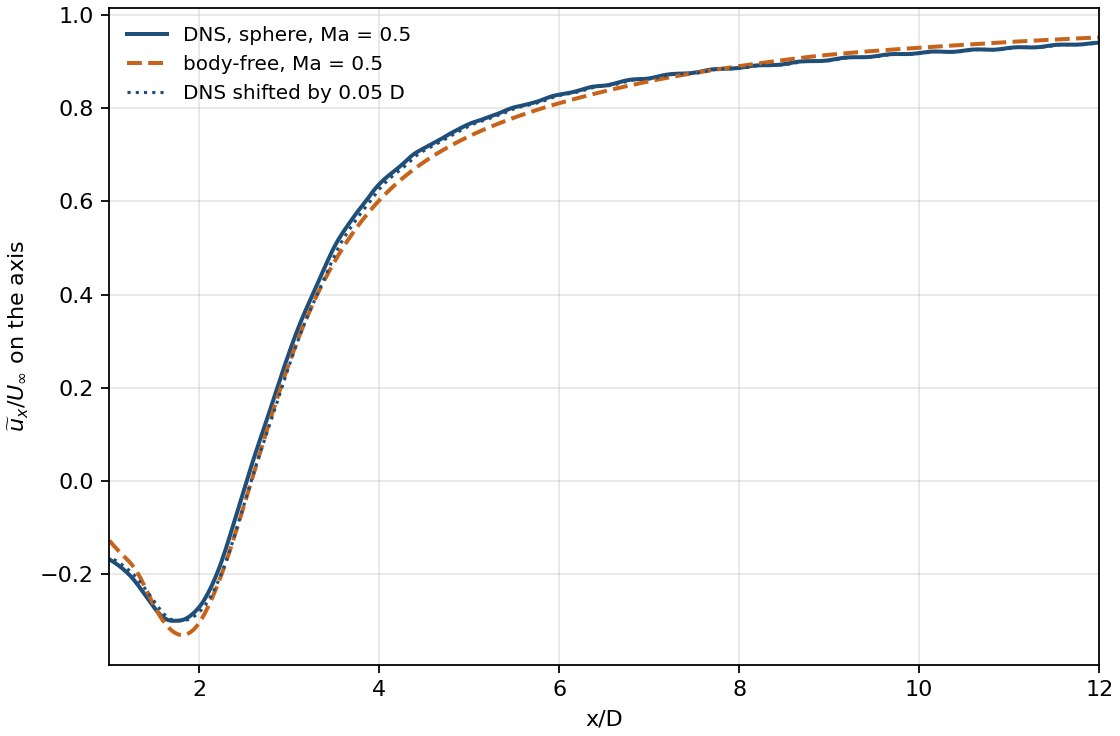} \\
(a) $\Ma = 0.3$ & (b) $\Ma = 0.5$
\end{tabular}
\caption{Mean streamwise velocity along the wake axis, $\widetilde{u}_x(x)/U_\infty$, for the DNS of sphere wakes and the body-free simulations at $\Ma=0.3$ and $0.5$. The tilde denotes the density-weighted average over time and azimuth. The body-free recirculation bubble closes $0.09D$ and $0.05D$ farther downstream, respectively, with similar downstream velocity recovery. The dotted line in (b) shows the DNS result shifted downstream by $0.05D$.}
\label{fig:uaxis}
\end{figure}

The recirculation bubble of the body-free wake closes $0.09D$ farther downstream at $\Ma=0.3$ ($x=2.48$ versus $2.39$) and $0.05D$ farther downstream at $\Ma=0.5$ ($x=2.57$ versus $2.52$). The mean axial velocity differs by at most $0.06\,U_\infty$ at $\Ma=0.3$ and by a few percent at $\Ma=0.5$, see figure~\ref{fig:uaxis}.

\begin{figure}[!htbp]
\centering
\begin{tabular}{@{}c@{\hspace{0.02\textwidth}}c@{}}
\includegraphics[width=0.48\textwidth]{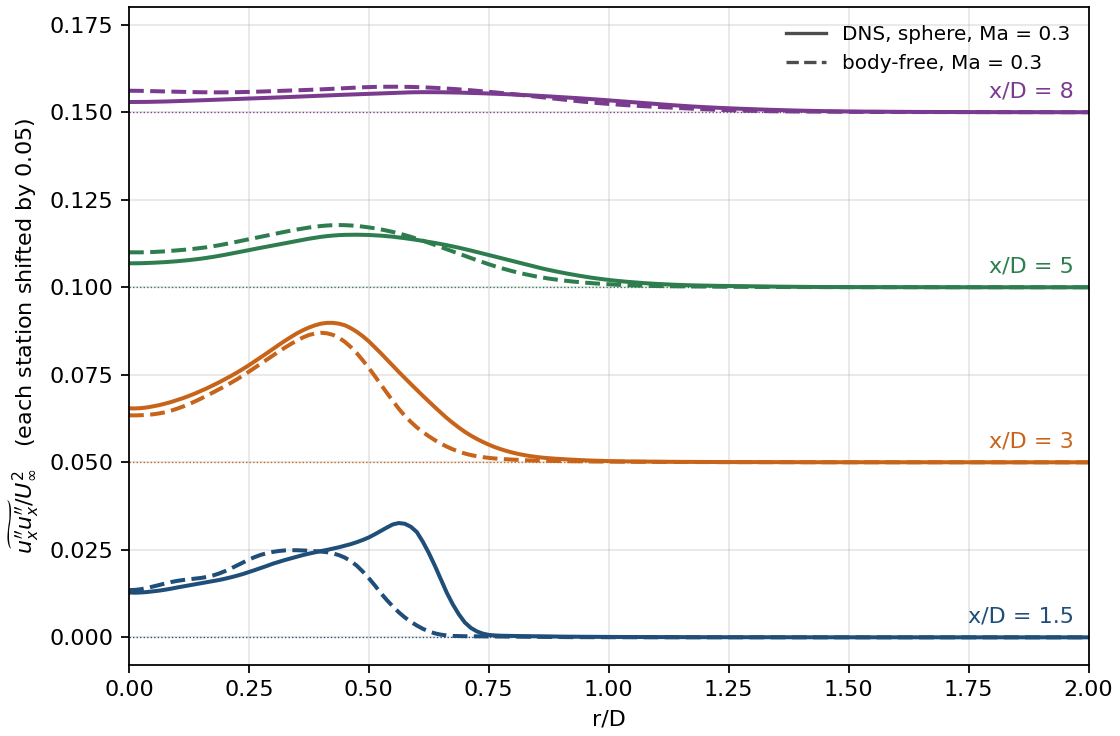} &
\includegraphics[width=0.48\textwidth]{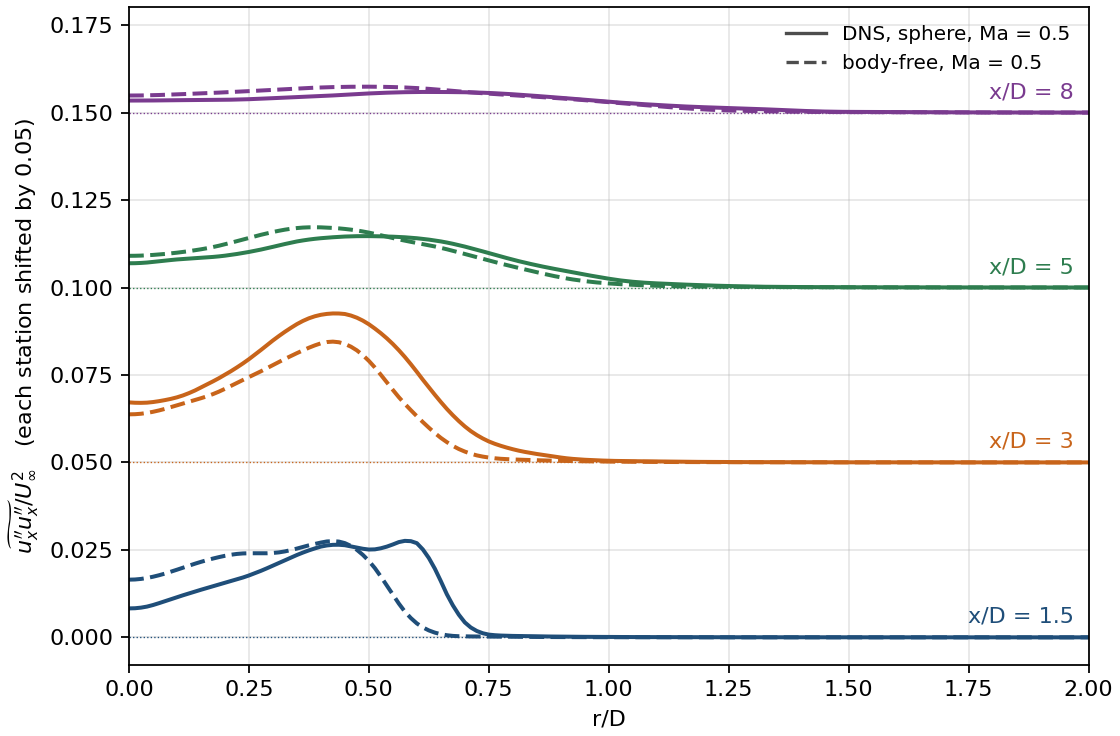} \\
(a) $\Ma = 0.3$ & (b) $\Ma = 0.5$
\end{tabular}
\caption{Radial profiles of the streamwise Reynolds stress, $\widetilde{u_x''u_x''}(r)/U_\infty^2$, at several stations $x/D$ in the DNS of sphere wakes and the body-free simulations at $\Ma=0.3$ and $0.5$. Here $u_x''$ is the fluctuation about the density-weighted mean, and the profile at each station is shifted upward by $0.05$. Differences are largest in the upstream shear layer and decrease downstream as the body-free fluctuation levels approach those of the sphere wake.}
\label{fig:uu}
\end{figure}

\begin{figure}[!htbp]
\centering
\begin{tabular}{@{}c@{\hspace{0.02\textwidth}}c@{}}
\includegraphics[width=0.48\textwidth]{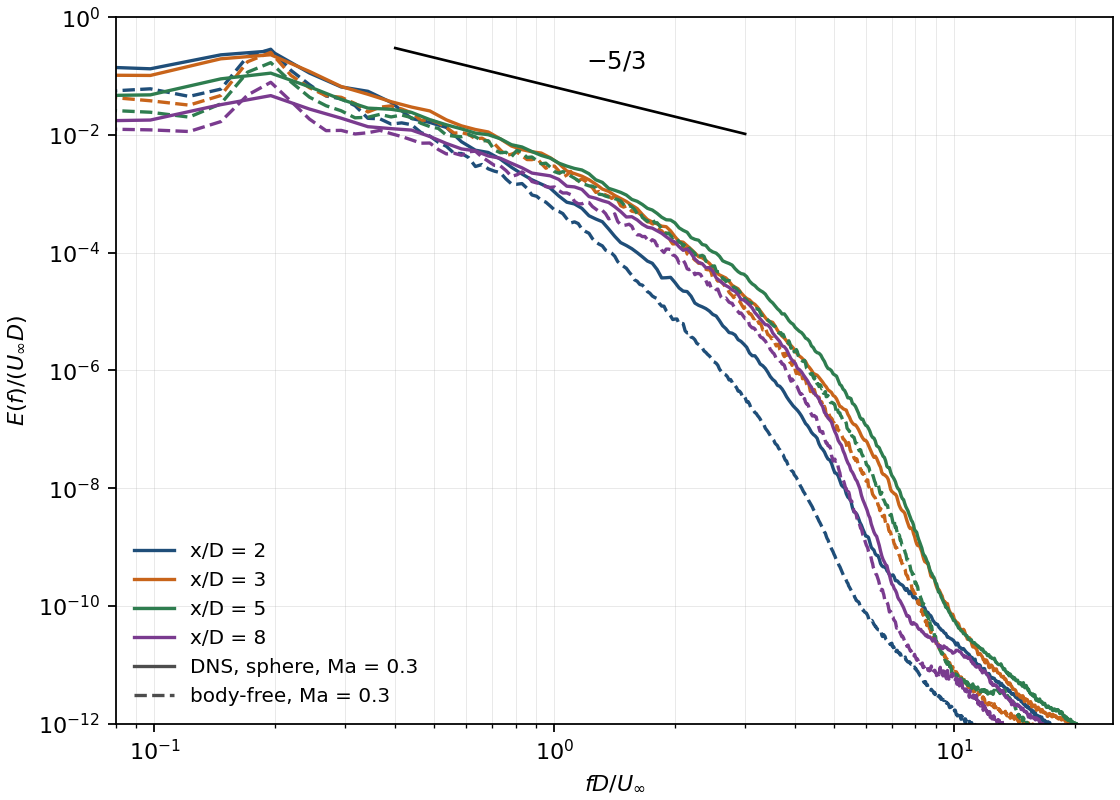} &
\includegraphics[width=0.48\textwidth]{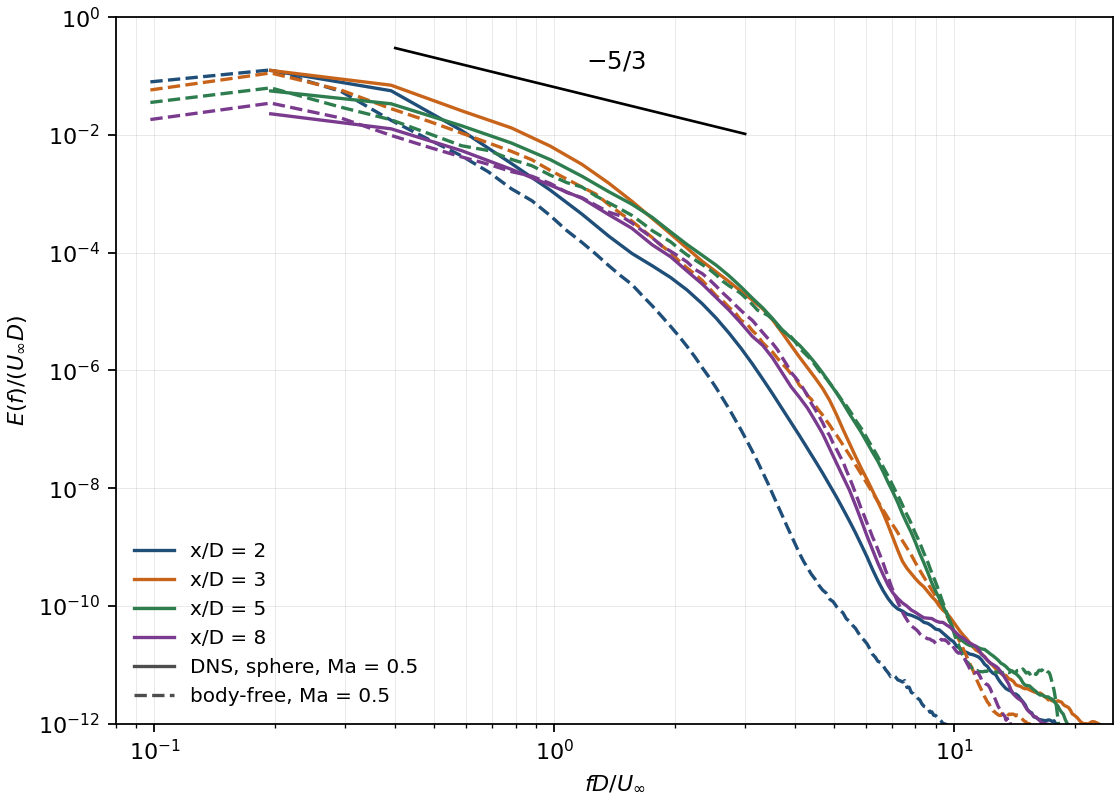} \\
(a) $\Ma = 0.3$ & (b) $\Ma = 0.5$
\end{tabular}
\caption{Velocity spectra, $E(f)/(U_\infty D)$, as a function of the frequency $fD/U_\infty$ at wake probes at several stations $x/D$ in the DNS of sphere wakes and the body-free simulations at $\Ma=0.3$ and $0.5$. The straight line indicates the $-5/3$ slope. The spectra show the same shedding frequency and similar frequency content.}
\label{fig:spec}
\end{figure}

Fluctuations are weaker in the body-free wake, especially near the inlet, but the difference decreases downstream. At $\Ma=0.3$, the peak streamwise Reynolds stress is $29\%$ lower than in the sphere wake at $x=3$, $9\%$ lower at $x=5$, and only $2\%$ lower at $x=8$ (figure~\ref{fig:uu}a). At $\Ma=0.5$, the Reynolds stresses are $20$--$40\%$ lower at $x=3$, and the differences reduce to $0$--$15\%$ from $x=5$ onward (figure~\ref{fig:uu}b). The largest difference upstream is in the separated shear layer; specifically, at $x=1.5$ and $\Ma=0.3$ the sphere wake has a pronounced peak of streamwise stress at $r=0.57$, whereas the body-free profile is flatter. The spectra agree more closely. At $\Ma=0.3$, both wakes shed at $\St\approx0.2$ and they have similar spectral shapes from $x=3$ onward (figure~\ref{fig:spec}a), while at $\Ma=0.5$ the spectra are similar in both shape and level (figure~\ref{fig:spec}b). Neither wake exhibits an inertial range, which is consistent with transitional flow at this Reynolds number.

With a steady mean streamwise velocity profile at the inflow, the body-free wake reproduces the shedding frequency of the sphere wake, and the end of the recirculation bubble differs by only $0.05$--$0.09D$. The shear-layer fluctuations develop over approximately two diameters, and the Reynolds stresses approach the sphere-wake values downstream. These results establish the reference case for the Mach-number series that follows.

\subsection{Effect of compressibility at a fixed inflow velocity profile}
\label{sec:series}

We next increase the Mach number while retaining the same inflow velocity profile (see table~\ref{tab:bfcases}). We check the inlet state before examining the waves and the wake response.

In the reference case, the mean inlet velocity differs from the prescribed profile by less than $0.001\,U_\infty$, and the density differs from its target by less than $0.3\%$. In case A, the velocity remains within $0.01\,U_\infty$ of the prescribed profile and the sound speed within $8\%$ of its target. The density follows the target in the supersonic region, $r>0.62$, but in the subsonic core it drops to $0.64$--$0.80$ compared with the target of $0.97$, because the pressure there is up to $30\%$ below its target. Therefore, case A retains approximately the reference velocity profile, but it has both a lower sound speed and a lighter core. The local stability analyses in \S\ref{sec:bfstab} use the simulated mean density and separate its effect from that of the sound speed.

\begin{figure}[!htbp]
\centering
\includegraphics[width=0.7\textwidth]{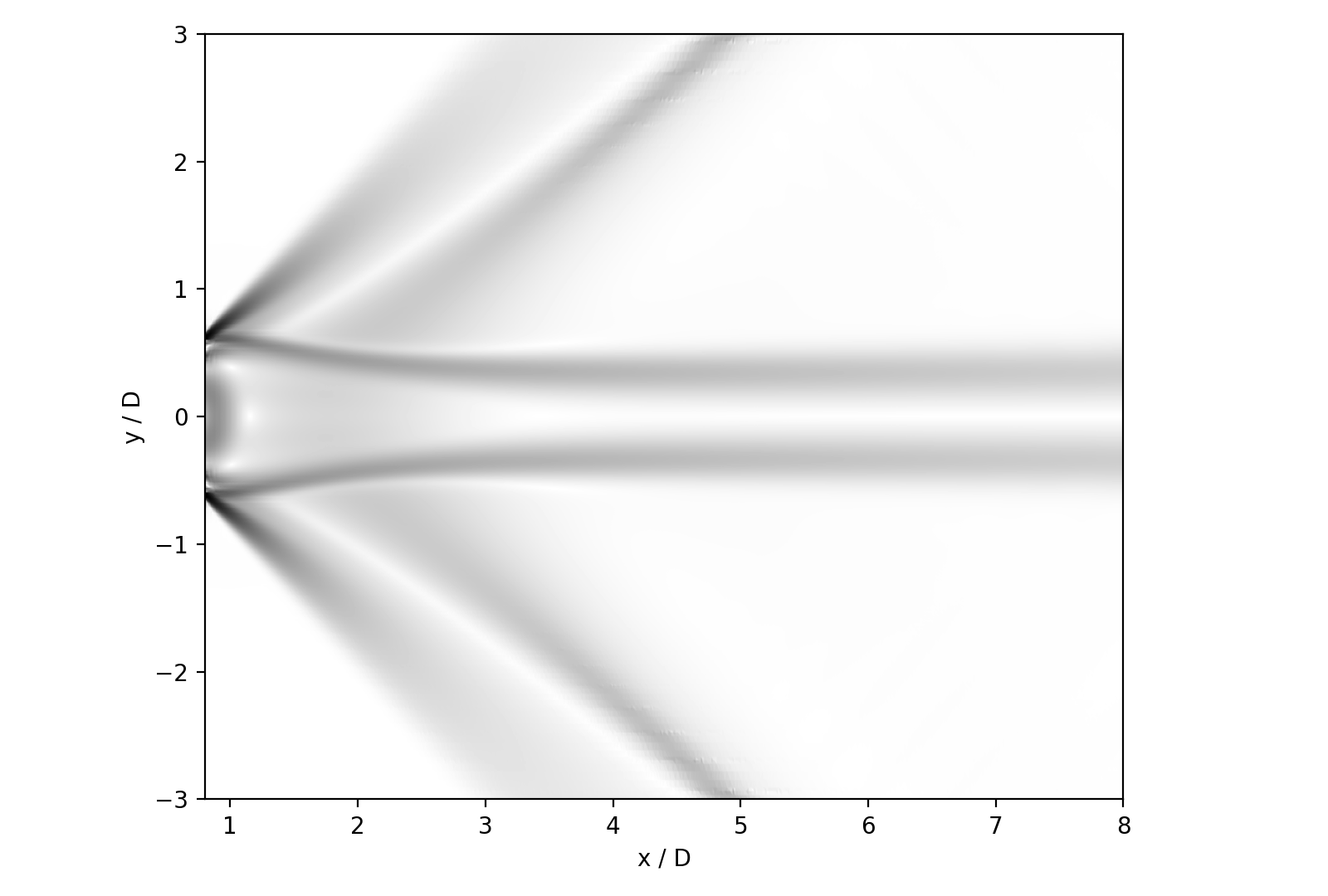}
\caption{Numerical Schlieren image of body-free case A (table~\ref{tab:bfcases}) at $\Ma=1.35$ in a meridional plane. The grayscale represents $\exp(-15\,|\nabla\rho|/G_0)$, with $G_0=20\,\rho_\infty/D$. An expansion fan emerges from the inlet shear-layer edge, followed by gradual recompression. No shock forms.}
\label{fig:bfschlieren}
\end{figure}

The wave field also differs from that behind the sphere. In the supersonic body-free wakes there is no bow shock, since there is no sphere, and so the free stream reaches the wake without crossing a shock. The remaining wave system is shown in figure~\ref{fig:bfschlieren}: an expansion fan leaves the edge of the inlet shear layer, and it is followed by a gradual recompression as the wake narrows. At $r=D$, the density rises by $28\%$ over $1.8D$, with a maximum density gradient of $0.2\,\rho_\infty/D$, which is two orders of magnitude below that of the bow shock of the sphere. The recompression behind the sphere at $\Ma=1.5$ is comparable, with a $23\%$ density increase over $2.4D$ at the same radius. The body-free configuration retains the expansion and recompression that are typical of a supersonic wake, but it eliminates the bow shock.

\begin{figure}[!htbp]
\centering
\begin{tabular}{@{}c@{\hspace{0.02\textwidth}}c@{}}
\includegraphics[width=0.48\textwidth]{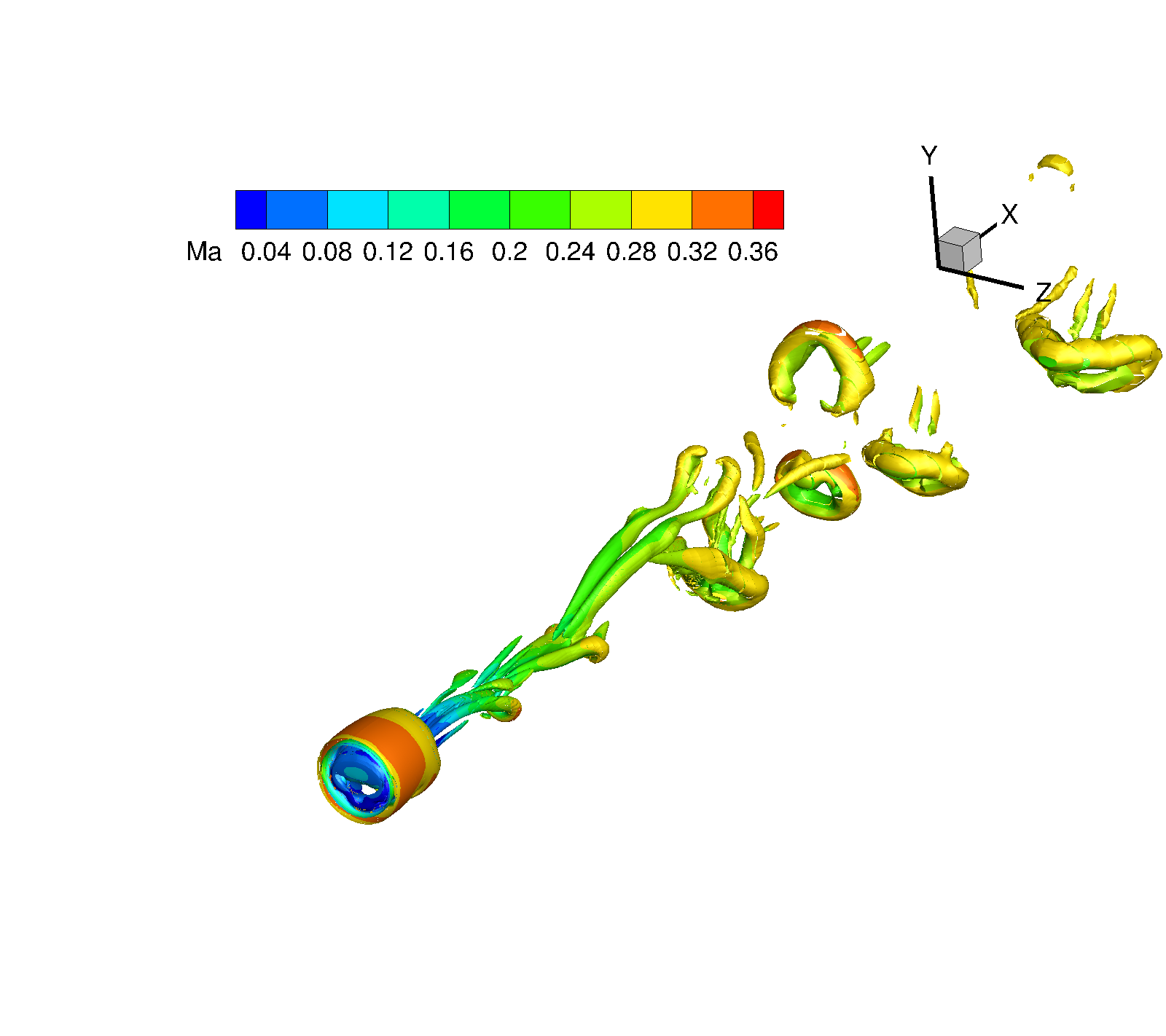} &
\includegraphics[width=0.48\textwidth]{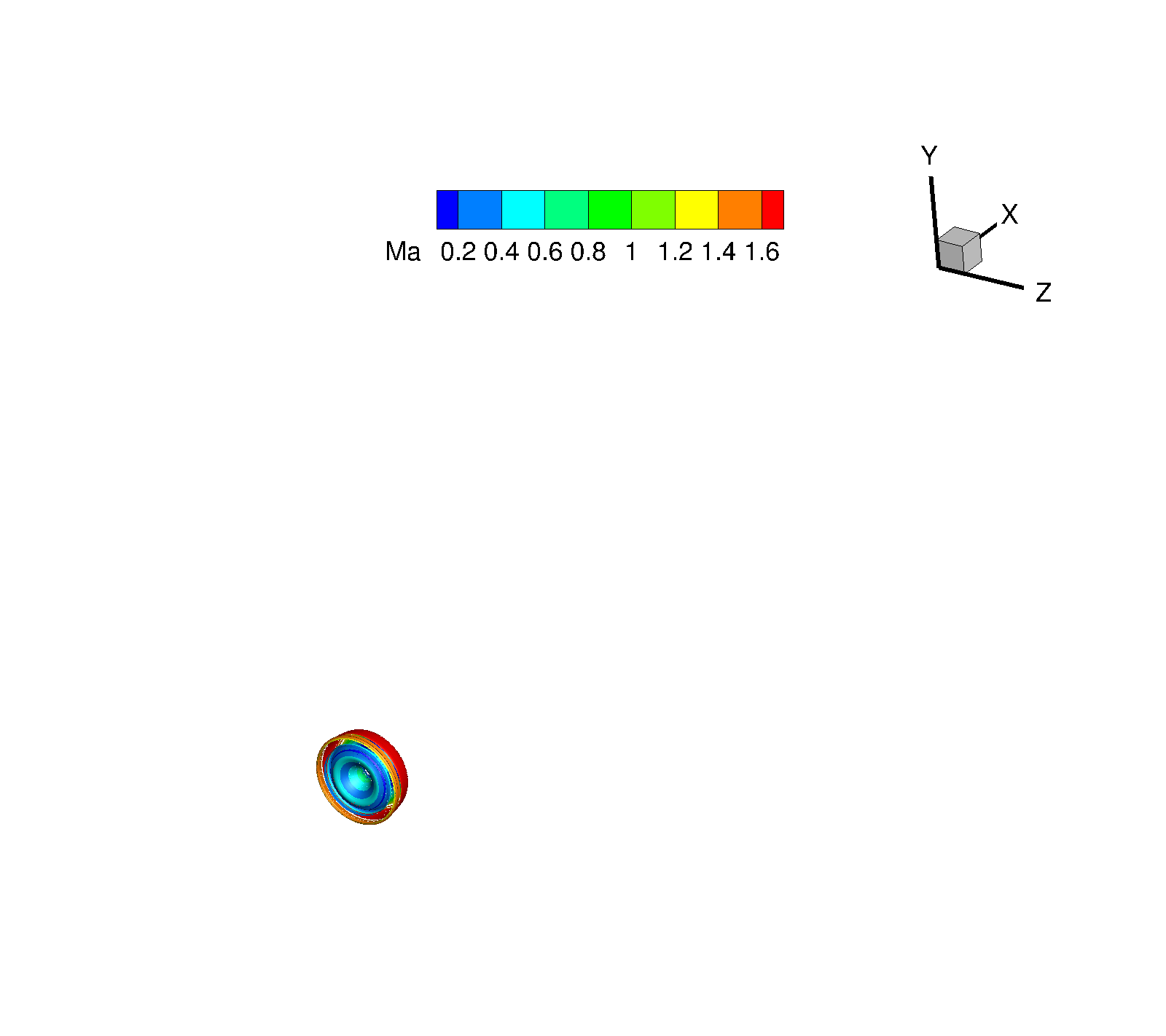} \\
(a) Reference, $\Ma = 0.3$ & (b) Case A, $\Ma = 1.35$ \\[1ex]
\includegraphics[width=0.48\textwidth]{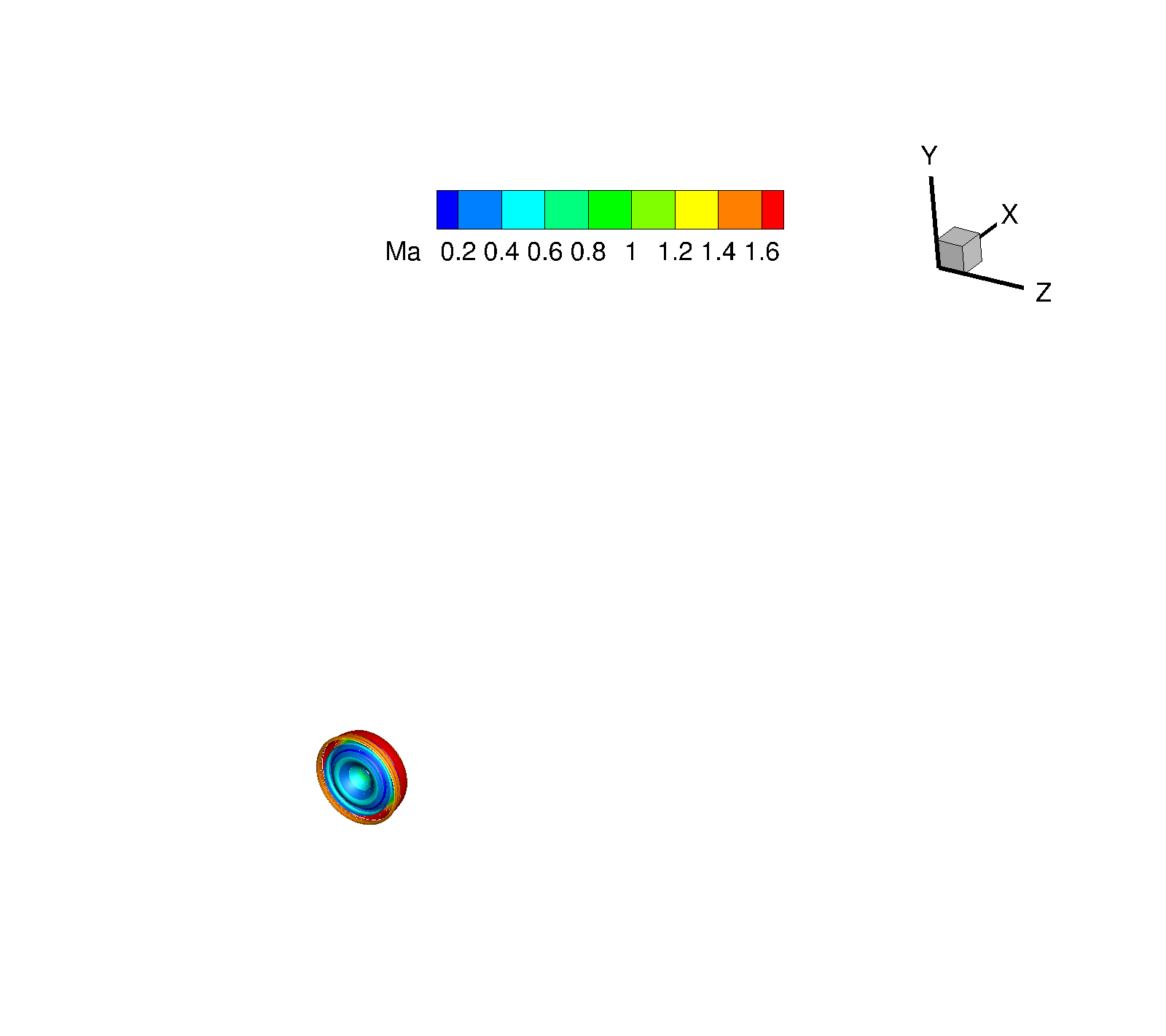} &
\includegraphics[width=0.48\textwidth]{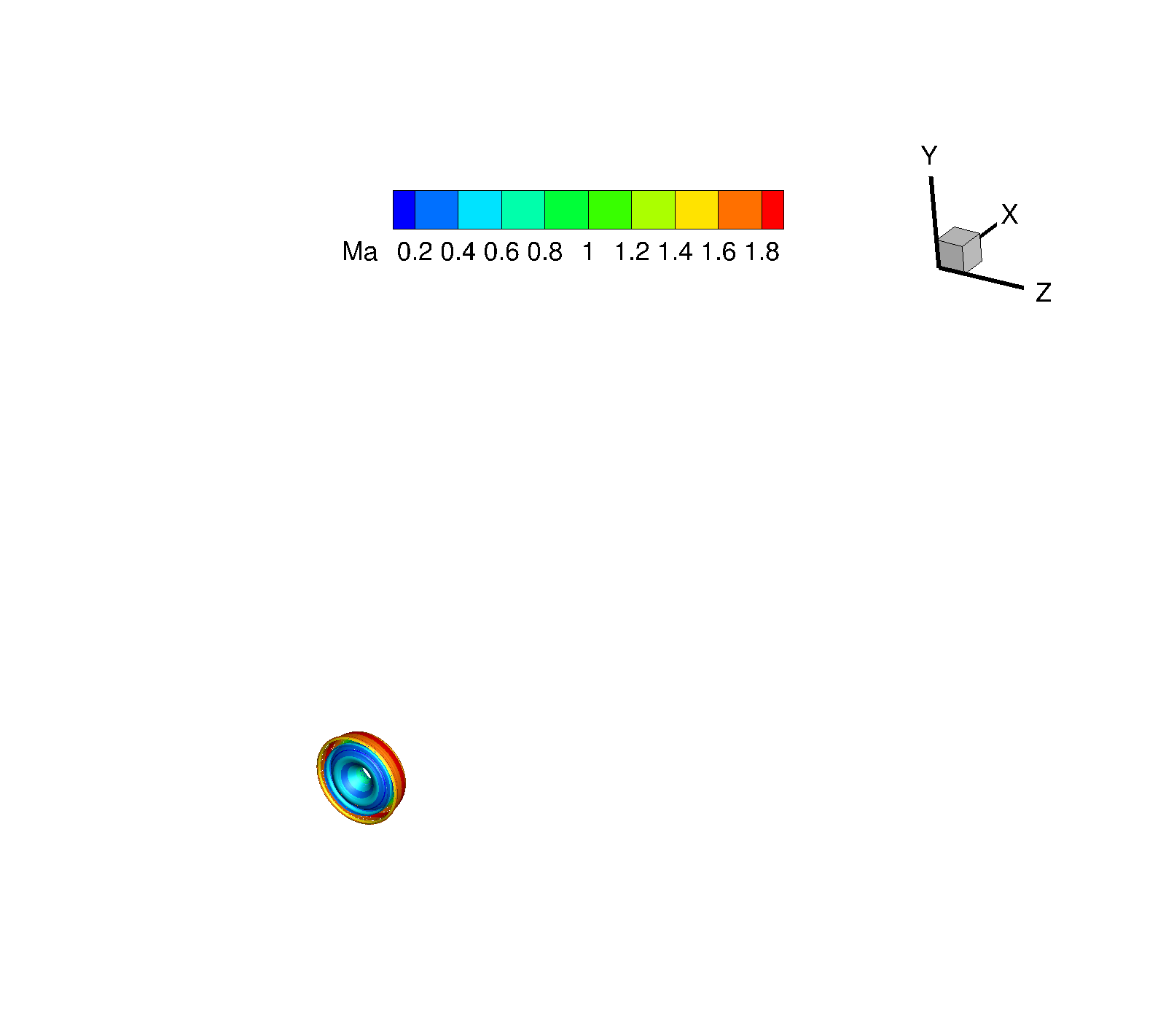} \\
(c) Case B, $\Ma = 1.35$ & (d) Case C, $\Ma = 1.5$
\end{tabular}
\caption{Body-free wakes for the reference case and cases A, B, and C, which are defined in table~\ref{tab:bfcases}. Isosurfaces at $Q = 0.1$ are colored by the local Mach number. Flow is from lower left to upper right, and the ring at the lower left marks the shear layer at the inflow plane. The figure shows hairpin shedding in (a) and an axisymmetric wake in the supersonic cases (b)--(d).}
\label{fig:bfq}
\end{figure}

Although there is no bow shock, the response of the wake is very different between the reference and the supersonic cases. At $\Ma=0.3$, hairpin loops are shed behind the recirculation bubble throughout the simulation, and loops and rings are convected downstream (figure~\ref{fig:bfq}a). At $\Ma=1.35$, both target density profiles (cases A and B) lead to axisymmetric wakes (figure~\ref{fig:bfq}b,c): the isosurfaces show only the inlet shear layer, the azimuthal root-mean-square of the radial velocity remains below $10^{-4}$ in the near wake, and the initial disturbance decays downstream. The wake is also axisymmetric at $\Ma=1.5$ (case C, figure~\ref{fig:bfq}d). Therefore, increasing the Mach number suppresses shedding even though the prescribed inflow velocity profile remains fixed.

\FloatBarrier
\subsection{Local stability of the body-free wakes and the role of sound speed}
\label{sec:bfstab}

To connect this change in the wake dynamics with the stability results of the previous section, we analyze the time- and azimuthally averaged body-free wakes over $x=0.9$--$4.1$. The peak absolute growth rates are listed in table~\ref{tab:stab}.

\begin{table}[ht]
\centering
\begin{tabular}{llccc}
\toprule
Case & $\Ma$ & Peak $\omega_{0,i}$ & Station $x$ & Absolutely unstable region \\
\midrule
Reference & 0.3 & $+0.299$ & 1.9 & $0.9 \le x \le 2.2$ \\
A & 1.35 & $+0.033$ & 1.5 & $1.1 \le x \le 1.8$ \\
B & 1.35 & $+0.006$ & 1.5 & near $x = 1.5$ only \\
C & 1.5 & $-0.021$ & 1.5 & none \\
\bottomrule
\end{tabular}
\caption{Peak absolute growth rate of the helical mode ($m=1$), its location, and the extent of the absolutely unstable region in the body-free wakes. Increasing Mach number reduces the peak growth rate and contracts the unstable region.}
\label{tab:stab}
\end{table}

At $\Ma=0.3$, the absolutely unstable region extends over more than one diameter. At $\Ma=1.35$, cases A and B retain a short region of positive absolute growth although their wakes are steady; however, the peak growth rates are ten to fifty times smaller than in the reference case. In case C, at $\Ma=1.5$, the growth is negative at every station that we examined. Therefore, the peak absolute growth rate changes sign between $\Ma=1.35$ and $1.5$, as in the mean sphere wake.

Weaker reverse flow cannot explain the reduction in growth. Strong axial reverse flow favors absolute instability in incompressible wakes \cite{monkewitz1988}. Here, however, the reverse flow becomes slightly stronger as the absolute growth decreases: the minimum axial velocity changes from $-0.50$ at $\Ma=0.3$ to $-0.55$ at $\Ma=1.35$ and $-0.56$ at $\Ma=1.5$.

\paragraph{Contributions of velocity, density, and sound speed.}
\label{sec:decomp}
We therefore examine density and sound speed by introducing them sequentially in equation~\eqref{eq:rayleigh}, keeping fixed the velocity profile of case A at its peak-growth station, $x=1.5$. With uniform density and $a\to\infty$, the absolute growth rate is $0.296$, which is close to the peak of $0.299$ in the $\Ma=0.3$ wake. Introducing the simulated density profile reduces the growth rate to $0.248$, and adding the simulated sound-speed profile lowers it further to $0.033$. In this decomposition, the density accounts for a reduction of $0.048$, whereas the finite sound speed contributes $0.215$, that is, approximately $80\%$ of the total reduction of $0.263$. This result is consistent with the fixed-velocity analysis of the sphere wake in \S\ref{sec:sweep}, where the sound speed is also responsible for most of the decrease.

\section{Conclusions}

We studied how increasing Mach number suppresses vortex shedding behind a sphere using direct numerical simulations, stability analysis, and body-free simulations.

At $\Rey=1000$, the simulations show hairpin shedding in the near wake at $\Ma=0.3$ and $0.8$. At $\Ma=1.35$, hairpin loops form only far downstream along a counter-rotating vortex pair, and this pair becomes steady at $\Ma=1.5$. In agreement with this transition, the peak local absolute growth rate of the helical mode in the mean wake decreases from $0.25$ at $\Ma=0.3$ to $0.04$ at $\Ma=1.35$, and it becomes negative at $\Ma=1.5$.

Disturbance-growth simulations on steady axisymmetric base flows give the critical Mach number above which near-wake shedding stops. It rises from $0.80$ at $\Rey=300$ to $2.00$ at $\Rey=5000$, and it is fitted by $\Ma_c=1.21\,(\Rey/1000)^{0.32}$. This fit agrees with the present three-dimensional simulations at $\Rey=1000$ and $5000$ as well as with published simulations over $\Rey=300$--$1000$.

To investigate the mechanism of this suppression, we employed body-free simulations, which provide a controlled comparison at a fixed prescribed inflow velocity. At $\Ma=0.3$, a steady mean-wake inflow regenerates three-dimensional hairpin shedding without the sphere, which extends the method developed for incompressible cylinder wakes. The mean velocity, the Reynolds stresses, and the spectra approach those of the sphere wake downstream. However, with the same prescribed velocity profile the wake becomes steady and axisymmetric at $\Ma=1.35$ for both target density profiles and at $\Ma=1.5$ for the Crocco--Busemann profile, although the strong reverse flow persists.

Local stability analysis shows a corresponding reduction in helical-mode growth. The peak absolute growth rate decreases from $0.30$ in the reference wake to $0.03$ and $0.006$ in the two cases at $\Ma=1.35$, and to $-0.02$ at $\Ma=1.5$. For case A at its peak-growth station, a sequential decomposition using the simulated profiles attributes approximately $80\%$ of the reduction to the finite sound speed and the remainder to density variations. The body-free simulations show that shedding can disappear while the prescribed inflow velocity profile remains fixed, and the local stability analysis identifies the compressibility of the disturbance as the dominant contributor to the reduction in absolute growth.

\appendix
\section{Verification against exact solutions}
\label{app:verification}

\begin{figure}[!htbp]
\centering
\includegraphics[width=0.6\textwidth]{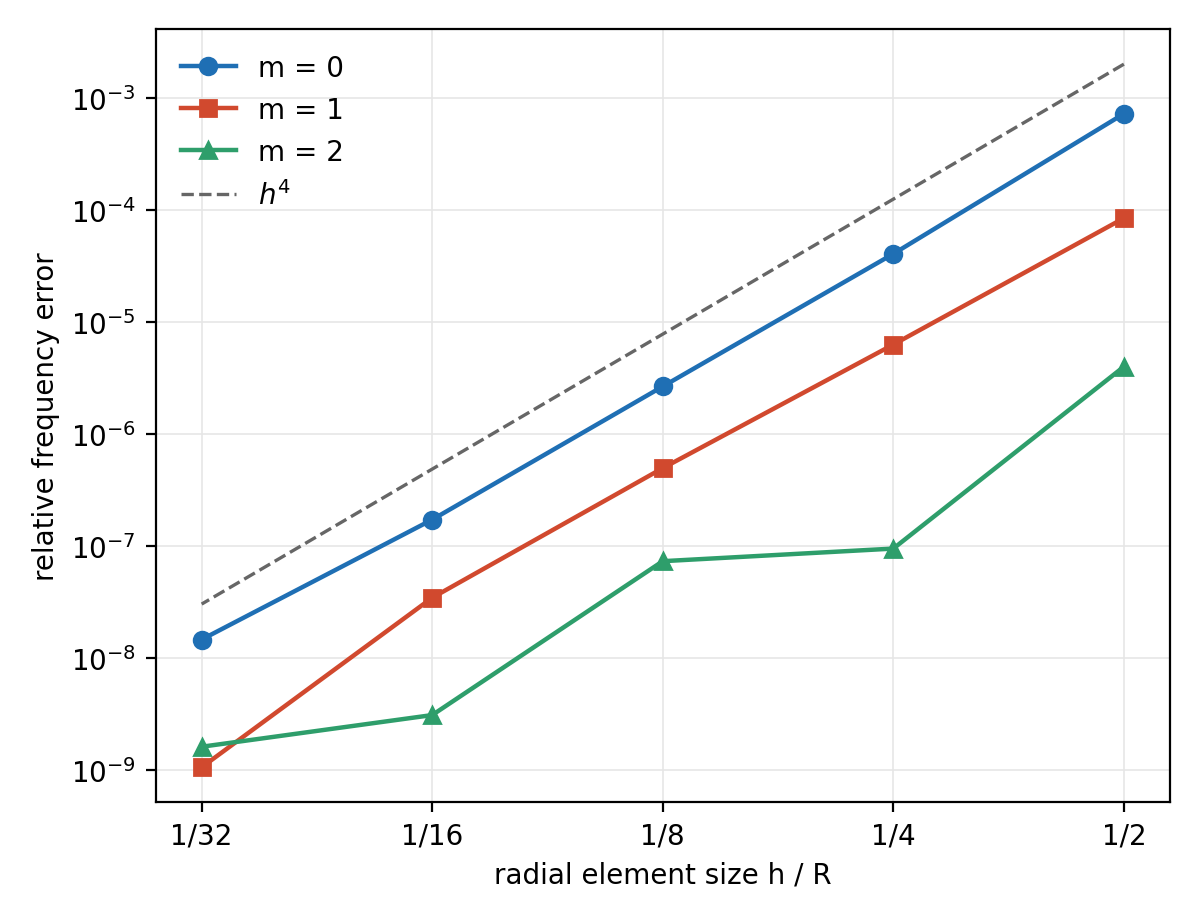}
\caption{Relative acoustic-frequency error in a rigid circular pipe versus radial element size $h/R$ for $m=0$, $1$, and $2$. The pressure amplitude is $10^{-6}\rho a^2$ for $m=0$ and $10^{-4}\rho a^2$ for $m=1$ and $2$. The dashed line indicates fourth-order scaling, followed by the $m=0$ and $1$ errors with the degree-two basis.}
\label{fig:pipeconv}
\end{figure}

We first verify the cylindrical solver using standing acoustic waves in a rigid circular pipe \cite{morse1968}. For the first radial mode at azimuthal wavenumber $m=0$, $1$, or $2$, the exact angular frequency is $\omega=j'_m a/R$, where $R$ is the pipe radius, $a$ is the sound speed, and $j'_m$ is the first positive zero of $J'_m$. We use five meshes with $2$--$32$ elements across the radius and 16 azimuthal planes. For this test, the time integration is performed with the explicit third-order Runge--Kutta scheme of Shu and Osher \cite{shu1988}, and the frequencies are extracted by a least-squares fit of the modal pressure amplitude over two periods. In figure~\ref{fig:pipeconv}, we plot the relative frequency error against $h/R$, where $h$ is the radial element size. For $m=0$ and $1$, the errors decrease approximately as $h^4$, and on the finest mesh they reach $1.5\times10^{-8}$ and $1\times10^{-9}$, respectively. For $m=2$, the error is below $10^{-7}$ with four elements, and it reaches $2\times10^{-9}$ on the finest mesh. With eight elements across the radius, all three errors are below $3\times10^{-6}$.

Additional tests check the cylindrical terms and the consistency of the implementation. The viscous heating in azimuthal shear flow agrees with the exact value to within $10^{-5}$, and viscous solid-body rotation remains steady. For uniform crossflow, the errors at $r=0$ are in the range $10^{-9}$ to $10^{-6}$. Finally, a computation with a single azimuthal plane reproduces the two-dimensional axisymmetric result, and the single- and multi-GPU computations agree bit for bit.

\section{Validation of DNS of sphere wake}
\label{app:validation}

In this appendix, we compare the sphere-wake DNS with published results at low Mach number, at $\Rey=1000$ and $5000$, with the DNS at $\Ma=0.8$ and $1.2$, and with bow-shock data; we then assess the azimuthal resolution.

\subsection{Comparison with published data at low Mach number}
\label{sec:validlow}

In table~\ref{tab:valid}, we compare the $\Ma=0.3$ simulation with incompressible results at $\Rey=1000$. The mean drag coefficient is $0.475$, of which $0.347$ is pressure drag and $0.128$ is viscous drag; this value is within the published range of $0.471$--$0.478$. The frequency of the helical mode is $\St\approx0.185$, which is below the reported range of $0.195$--$0.205$. The drag also exhibits a slow modulation at $\St\approx0.02$.

\begin{table}[ht]
\centering
\begin{tabular}{lll}
\toprule
 & Drag coefficient & Strouhal number \\
\midrule
Present, $\Ma = 0.3$ & 0.475 & 0.185 \\
Tomboulides \& Orszag \cite{tomboulides2000} & & 0.195 \\
Sakamoto \& Haniu \cite{sakamoto1990} & & 0.195--0.205 \\
Campregher \emph{et al.} \cite{campregher2009} & 0.478 & \\
Correlation cited in \cite{campregher2009} & 0.471 & \\
\bottomrule
\end{tabular}
\caption{Mean drag coefficient and shedding Strouhal number for the sphere at $\Rey=1000$. At $\Ma=0.3$, drag falls within the published incompressible range, while the shedding frequency is slightly lower.}
\label{tab:valid}
\end{table}

\subsection{Comparison with published data at \texorpdfstring{$\Rey = 5000$}{Re = 5000}}
\label{sec:valid5000}

We now validate the solver at the highest Reynolds number that we consider. To this end, we perform a simulation at $\Rey=5000$ and $\Ma=0.3$, with the same mesh, resolution, and time step as in the other two $\Rey=5000$ cases. The simulation runs for $150$ time units, and we collect statistics over the last $90$, that is, about $18$ shedding cycles. We compare with two incompressible DNS at the same Reynolds number, that of Rodr\'iguez \emph{et al.} \cite{rodriguez2010} and that of Seidl \emph{et al.} \cite{seidl1998}, in which the sphere is held at the rear by a thin cylindrical support; the results are listed in table~\ref{tab:valid5000}.

The boundary layer separates laminarly at $88.5^\circ$ from the front stagnation point, whereas the two references report approximately $89^\circ$ and $89.5^\circ$. The mean wall pressure reaches its minimum at $72.1^\circ$, compared with $72^\circ$ in \cite{rodriguez2010} and $71^\circ$ in \cite{seidl1998}. The minimum pressure coefficient is $-0.49$ and the base pressure coefficient is $-0.24$; the corresponding values that we read from the published pressure distributions are approximately $-0.47$ and $-0.25$ in \cite{rodriguez2010}, and $-0.47$ and $-0.24$ in \cite{seidl1998}. The mean recirculation region extends $2.03D$ downstream of the rear of the sphere, which lies between the two published values, $1.81$ \cite{rodriguez2010} and $2.1$ \cite{seidl1998}.

We obtain a mean drag coefficient of $0.400$, of which $0.350$ is pressure drag and $0.050$ is viscous drag. Seidl \emph{et al.} \cite{seidl1998} report $0.38$ at the same Reynolds number, and the DNS of Rodr\'iguez \emph{et al.} \cite{rodriguez2011} at $\Rey=3700$ gives $0.394$; our value is within $5\%$ of the former and $2\%$ of the latter. Neither reference at $\Rey=5000$ reports the shedding frequency, and so we compare it with the value at $\Rey=3700$. The velocity spectra in the wake, between $x=3$ and $10$, have their maximum at $\St\approx0.20$, whereas the value reported in \cite{rodriguez2011} is $0.215$; this difference is $7\%$.

\begin{table}[ht]
\centering
\begin{tabular}{lllll}
\toprule
 & Present & Ref.~\cite{rodriguez2010} & Ref.~\cite{seidl1998} & Ref.~\cite{rodriguez2011} \\
 & $\Rey=5000$ & $\Rey=5000$ & $\Rey=5000$ & $\Rey=3700$ \\
\midrule
Separation angle & $88.5^\circ$ & $\approx 89^\circ$ & $89.5^\circ$ & $89.5^\circ$ \\
Angle of minimum pressure & $72.1^\circ$ & $72^\circ$ & $71^\circ$ & \\
Minimum pressure coefficient & $-0.49$ & $\approx -0.47$ & $\approx -0.47$ & \\
Base pressure coefficient & $-0.24$ & $\approx -0.25$ & $\approx -0.24$ & \\
Recirculation length & $2.03$ & $1.81$ & $2.1$ & \\
Drag coefficient & $0.400$ & & $0.38$ & $0.394$ \\
Strouhal number & $0.20$ & & & $0.215$ \\
\bottomrule
\end{tabular}
\caption{Mean-flow quantities for the sphere at $\Rey=5000$ and $\Ma=0.3$, compared with incompressible DNS. Angles are measured from the front stagnation point, and the recirculation length is measured from the rear of the sphere in units of $D$. Values marked $\approx$ are read from the published figures. The separation angle, the pressure distribution, the recirculation length, and the drag agree with the published data at the same Reynolds number, and the shedding frequency is close to the value at $\Rey=3700$.}
\label{tab:valid5000}
\end{table}

\subsection{Comparison with direct numerical simulation at \texorpdfstring{$\Ma = 0.8$ and $1.2$}{Ma = 0.8 and 1.2}}
\label{sec:validnagata}

For a comparison in compressible flow, we use the simulations of Nagata \emph{et al.} \cite{nagata2020}, who considered flow past a sphere at $\Rey=1000$ using a sixth-order finite-difference scheme on a body-fitted grid. In table~\ref{tab:nagata}, we compare our results at $\Ma=0.8$ and $1.2$ with theirs, which we digitized from their figures 6, 11, and 14.

At $\Ma=1.2$, our drag coefficient is $1.06$ compared with $1.05$ in their study, and the pressure and viscous drag agree within $3\%$ and $1\%$, respectively. At $\Ma=0.8$, the drag coefficients are $0.696$ and $0.647$, with differences of approximately $7\%$ in both the total and the viscous drag. At $\Ma=1.2$, we obtain $\St=0.146$ from the helical mode at 50 wake probes, compared with their value of $0.168$ from the velocity spectrum at the point of maximum turbulent kinetic energy. The recirculation bubble in our simulations ends at $x=2.98$ and $2.30$ at $\Ma=0.8$ and $1.2$, respectively (that is, the bubble lengths in table~\ref{tab:sphere} plus the sphere radius), compared with $2.62$ and $2.48$ in their study. The two measurements use different definitions: we locate the end of the bubble on the wake axis, whereas Nagata \emph{et al.} identify the farthest downstream point of reverse flow, whether it is on or off the axis. Both studies find unsteady wakes at these Mach numbers and a steady wake at $\Ma=1.5$.

\begin{table}[ht]
\centering
\begin{tabular}{llcc}
\toprule
$\Ma$ & Quantity & Present & Nagata \emph{et al.} \cite{nagata2020} \\
\midrule
0.8 & Drag coefficient & 0.696 & 0.647 \\
0.8 & Viscous part & 0.133 & 0.124 \\
0.8 & Bubble ends at $x$ & 2.98 & 2.62 \\
1.2 & Drag coefficient & 1.06 & 1.05 \\
1.2 & Pressure part & 0.896 & 0.874 \\
1.2 & Viscous part & 0.163 & 0.164 \\
1.2 & Strouhal number & 0.146 & 0.168 \\
1.2 & Bubble ends at $x$ & 2.30 & 2.48 \\
\bottomrule
\end{tabular}
\caption{Comparison with the direct numerical simulations of Nagata \emph{et al.} \cite{nagata2020} at $\Rey = 1000$. The mean drag differs by about $1\%$ at $\Ma = 1.2$ and $7\%$ at $\Ma = 0.8$.}
\label{tab:nagata}
\end{table}

\subsection{Bow shock}
\label{sec:validshock}

In addition to the drag and shedding statistics, the stagnation density and the stand-off distance of the bow shock provide two checks of the shock capturing in supersonic flow. Along the axis, the flow crosses a normal shock before it reaches the front stagnation point. For a normal shock followed by isentropic deceleration to rest, the stagnation density is given by
\begin{equation}
\frac{\rho_0}{\rho_\infty}
=\frac{(\gamma+1)\Ma^2}{(\gamma-1)\Ma^2+2}
\left[1+\frac{\gamma-1}{2}\Ma_2^2\right]^{1/(\gamma-1)},
\qquad
\Ma_2^2=\frac{(\gamma-1)\Ma^2+2}{2\gamma\Ma^2-(\gamma-1)},
\label{eq:pitot}
\end{equation}
where $\Ma_2$ is the post-shock Mach number. In all three supersonic simulations at $\Rey=1000$, the stagnation density agrees with equation~\eqref{eq:pitot} to within $0.2\%$, see table~\ref{tab:shock}.

\begin{figure}[!htbp]
\centering
\includegraphics[width=0.65\textwidth]{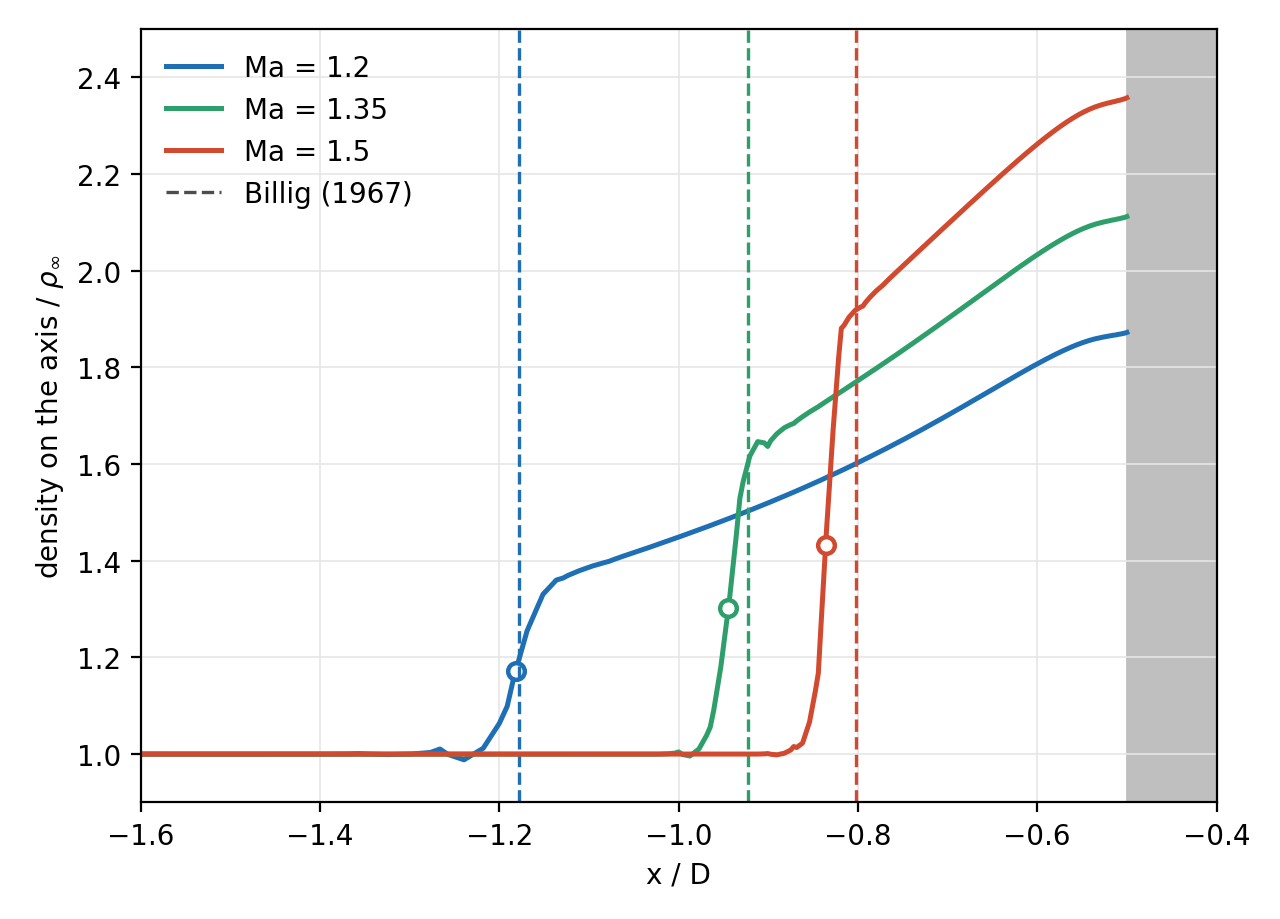}
\caption{Axial density profiles upstream of the sphere at $\Rey=1000$ for $\Ma=1.2$, $1.35$, and $1.5$. Circles mark the points used to measure shock stand-off distance, dashed lines indicate shock positions from Billig's correlation \cite{billig1967}, and the gray band denotes the sphere. The profiles show the captured shock location and sharpness, followed by the density rise toward the stagnation point.}
\label{fig:axisrho}
\end{figure}

We measure the shock stand-off distance $\Delta$ from the front surface of the sphere to the point on the axis where the density is halfway between its free-stream and normal-shock values. Billig's correlation \cite{billig1967}, which was fitted to wind-tunnel measurements at high Reynolds number, gives $\Delta/D=0.0715\exp(3.24/\Ma^2)$. At $\Rey=1000$, we obtain $0.682$, $0.444$, and $0.336$ for $\Ma=1.2$, $1.35$, and $1.5$, respectively, compared with $0.678$, $0.423$, and $0.302$ from the correlation (table~\ref{tab:shock}). In figure~\ref{fig:axisrho}, we plot the axial density profiles together with the shock positions predicted by the correlation. The density jump extends over $0.05$--$0.1D$, and it is followed by a smooth rise to the stagnation value. Our stand-off distances exceed the correlation by approximately $0.5\%$, $5\%$, and $11\%$, respectively, which is consistent with the Reynolds-number dependence that we examine below.

\begin{table}[ht]
\centering
\begin{tabular}{cccccc}
\toprule
$\Ma$ & $\Delta/D$, present & $\Delta/D$, Billig \cite{billig1967} & difference & $\rho_0/\rho_\infty$, present & $\rho_0/\rho_\infty$, eq.~\eqref{eq:pitot} \\
\midrule
1.2  & 0.682 & 0.678 & $+0.5\%$ & 1.872 & 1.869 \\
1.35 & 0.444 & 0.423 & $+5.1\%$ & 2.111 & 2.109 \\
1.5  & 0.336 & 0.302 & $+11.3\%$ & 2.357 & 2.354 \\
\bottomrule
\end{tabular}
\caption{Bow-shock stand-off distance and front stagnation density at $\Rey=1000$. The stagnation density agrees with the normal-shock prediction to within $0.2\%$, while the stand-off distance follows the Mach-number trend of Billig's correlation.}
\label{tab:shock}
\end{table}

\begin{figure}[!htbp]
\centering
\includegraphics[width=0.75\textwidth]{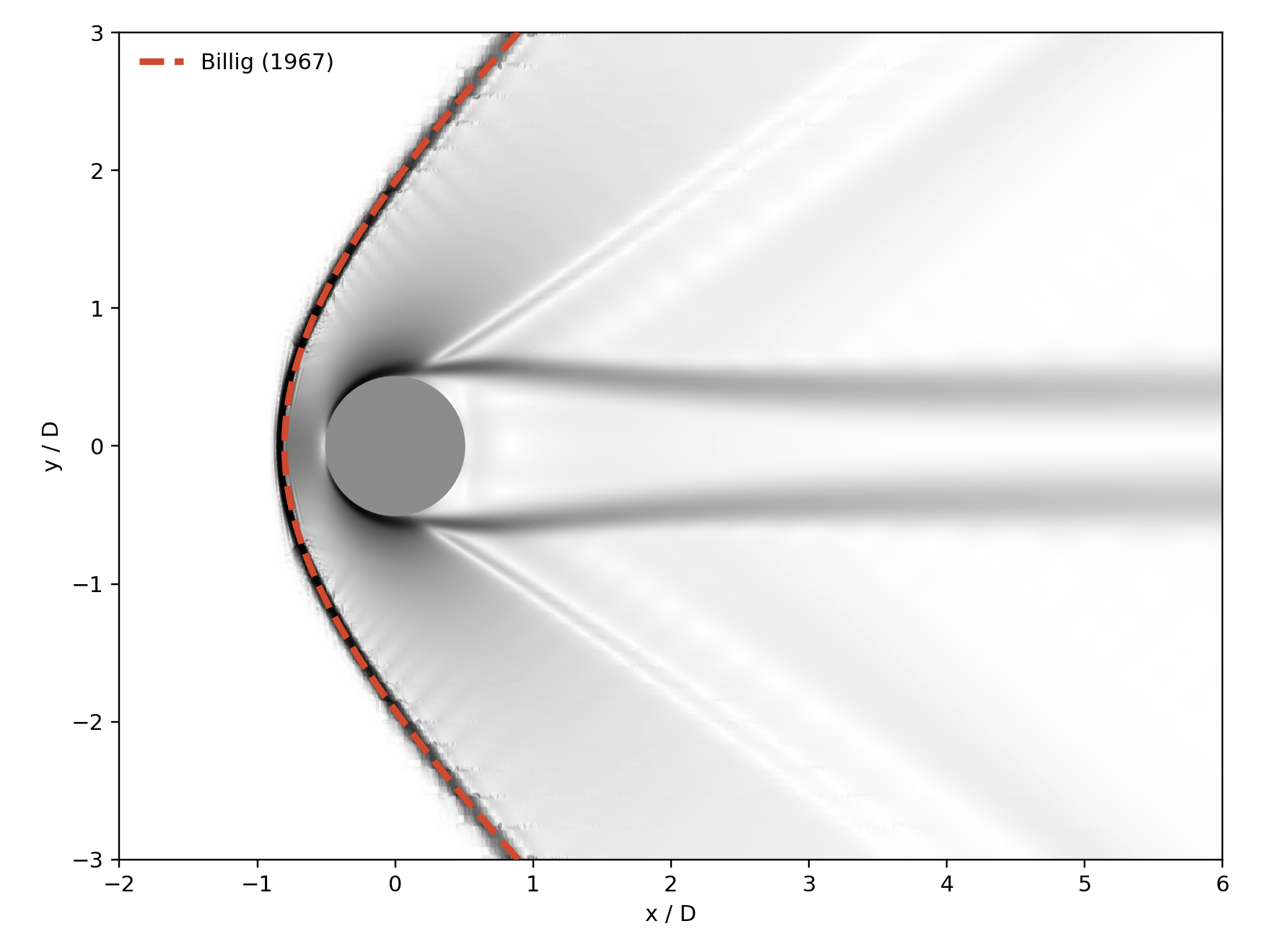}
\caption{Numerical Schlieren image in a meridional plane at $\Rey=1000$ and $\Ma=1.5$. The grayscale represents $\exp(-15\,|\nabla\rho|/|\nabla\rho|_{\max})$. The dashed line shows Billig's bow-shock correlation \cite{billig1967}, equation~\eqref{eq:billigshape}, evaluated using only Mach number and sphere diameter, without fitting to the computed field. The computed shock closely follows the predicted position and shape.}
\label{fig:schlieren}
\end{figure}

The shock shape tests not only the stand-off distance but also the curvature at the axis and the far-field angle. Billig \cite{billig1967} approximated the shape by a hyperbola,
\begin{equation}
x_s(r)=-\frac{D}{2}-\Delta
+R_c\cot^2\beta\left[\left(1+\frac{r^2\tan^2\beta}{R_c^2}\right)^{1/2}-1\right],
\qquad
\frac{R_c}{D}=0.5715\exp\!\left[\frac{0.54}{(\Ma-1)^{1.2}}\right],
\label{eq:billigshape}
\end{equation}
where $R_c$ is the radius of curvature at the axis and $\beta=\sin^{-1}(1/\Ma)$ is the Mach angle. In figure~\ref{fig:schlieren}, we overlay this curve on a numerical Schlieren image at $\Rey=1000$ and $\Ma=1.5$. We see that the computed bow shock follows equation~\eqref{eq:billigshape} from the axis to $r=3D$. The image also shows the expansion around the sphere, the separated shear layer, and the recompression wave that forms as the shear layer turns toward the axis.

\begin{figure}[!htbp]
\centering
\includegraphics[width=0.7\textwidth]{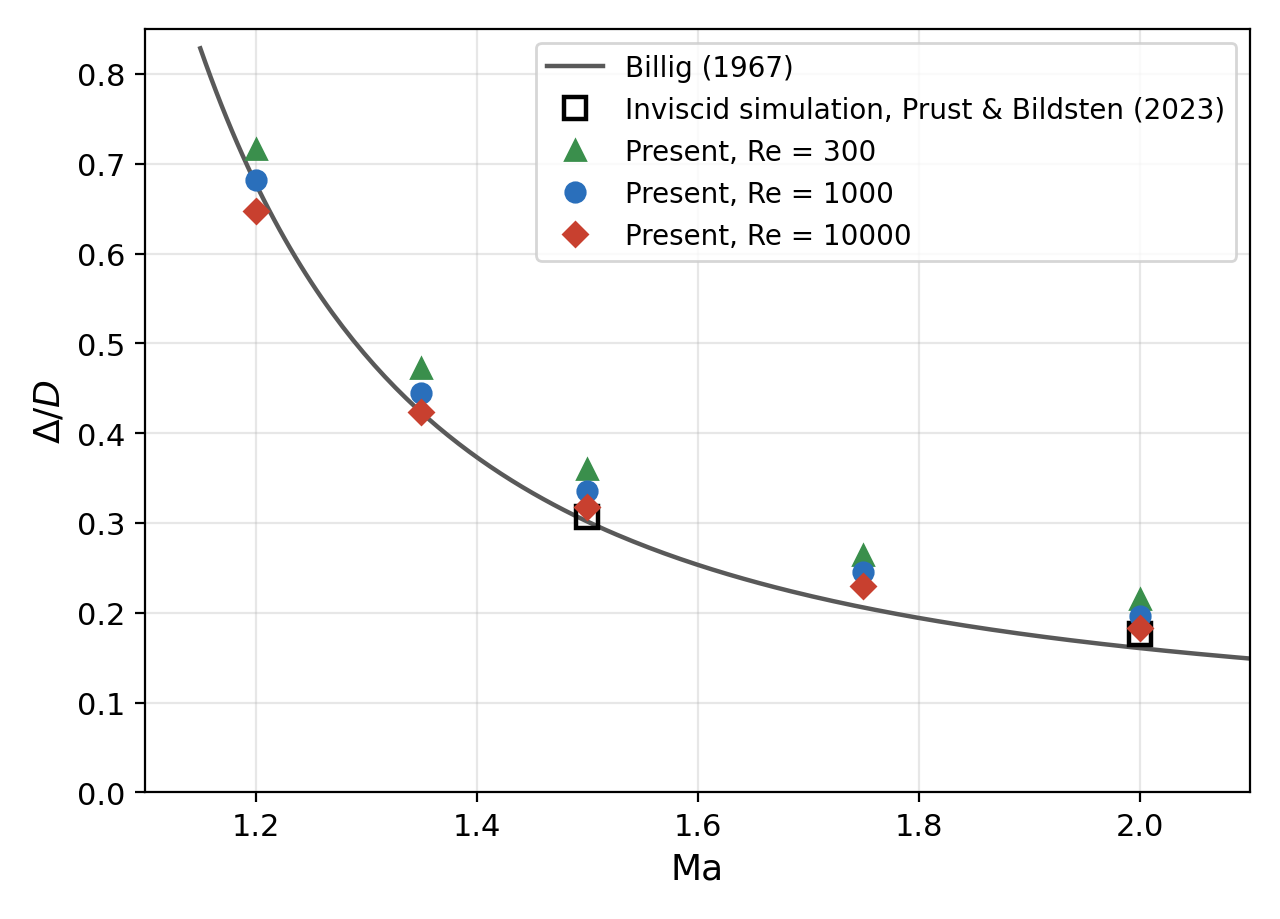}
\caption{Bow-shock stand-off distance versus Mach number for three Reynolds numbers, compared with Billig's wind-tunnel correlation \cite{billig1967} and the inviscid simulations of Prust and Bildsten \cite{prust2023}. The stand-off distance approaches the inviscid values as Reynolds number increases.}
\label{fig:standoff}
\end{figure}

To examine the finite-Reynolds-number differences noted above, we compare the stand-off distances at different Reynolds numbers. The stand-off distance depends on the Reynolds number through the boundary layer at the front of the sphere and through the finite thickness of the shock. In figure~\ref{fig:standoff}, we compare $\Delta$ for the steady axisymmetric base flows at $\Rey=300$, $1000$, and $10\,000$ (see \S\ref{sec:basemethod}). At every Mach number, $\Delta$ decreases as the Reynolds number increases. For these three Reynolds numbers, $\Delta/D$ is $0.360$, $0.336$, and $0.318$ at $\Ma=1.5$, and $0.215$, $0.197$, and $0.183$ at $\Ma=2.0$, respectively. The inviscid simulations of Prust and Bildsten \cite{prust2023} give $0.306$ and $0.177$, and so our results at $\Rey=10\,000$ are within $4\%$ of their values. Billig's correlation predicts $0.302$ and $0.161$; at $\Ma=2.0$, it underestimates the stand-off distance relative to both simulations.

\subsection{Azimuthal resolution study}
\label{sec:validplanes}

Finally, we assess the sensitivity to the azimuthal resolution by repeating the simulation at $\Rey=1000$ and $\Ma=0.3$ with 128 planes instead of 64 on the same meridional mesh. The refined run starts from the 64-plane solution at $t=136$ and continues to $t=198$. We compare statistics over equal intervals of $48$ time units, that is, $88\le t\le136$ for 64 planes and $150\le t\le198$ for 128 planes; the results are summarized in table~\ref{tab:planes}.

The drag coefficient changes from $0.483$ to $0.482$, and the pressure and viscous contributions each change by less than $0.3\%$. At $r=0.1$, the mean streamwise velocity changes sign at $x=2.29$ in both runs, which shows that the extent of the recirculation at this radius is unchanged. Outside the bubble, the mean streamwise velocities at the wake probes differ by at most $0.02$, while the root-mean-square velocity fluctuations differ by approximately $10\%$ or less. The largest difference is in the reverse flow near the axis; specifically, at $x=1.5$ and $r=0.1$ the mean streamwise velocity changes from $-0.24$ with 64 planes to $-0.30$ with 128 planes.

\begin{table}[ht]
\centering
\begin{tabular}{lcc}
\toprule
Quantity & 64 planes & 128 planes \\
\midrule
Drag coefficient & 0.483 & 0.482 \\
Pressure part & 0.353 & 0.352 \\
Viscous part & 0.130 & 0.129 \\
Sign change of $\overline{u}$ at $r = 0.1$, $x$ & 2.29 & 2.29 \\
$\overline{u}$ at $(x, r) = (1.5, 0.1)$ & $-0.236$ & $-0.303$ \\
$\overline{u}$ at $(3, 0.1)$ & 0.410 & 0.413 \\
$\overline{u}$ at $(3, 0.5)$ & 0.769 & 0.788 \\
$\overline{u}$ at $(5, 0.5)$ & 0.876 & 0.883 \\
$\overline{u}$ at $(10, 0.5)$ & 0.940 & 0.942 \\
$u_{\mathrm{rms}}$ at $(3, 0.5)$ & 0.185 & 0.172 \\
$v_{\mathrm{rms}}$ at $(3, 0.5)$ & 0.126 & 0.114 \\
$w_{\mathrm{rms}}$ at $(3, 0.5)$ & 0.111 & 0.110 \\
$u_{\mathrm{rms}}$ at $(5, 0.5)$ & 0.121 & 0.117 \\
$u_{\mathrm{rms}}$ at $(10, 0.5)$ & 0.059 & 0.057 \\
\bottomrule
\end{tabular}
\caption{Azimuthal-resolution comparison for the sphere at $\Rey=1000$ and $\Ma=0.3$, using 64 and 128 planes and statistics averaged over $48$ time units in each run. Here $\overline{u}$ is the mean streamwise velocity and $u_{\mathrm{rms}}$, $v_{\mathrm{rms}}$, and $w_{\mathrm{rms}}$ are the root-mean-square axial, radial, and azimuthal velocity fluctuations. Drag, recirculation extent, and the mean velocity outside the bubble change little with increased resolution.}
\label{tab:planes}
\end{table}

\section*{Author contributions}

Zhicheng Wang developed the version of the compressible Navier--Stokes solver used in this study and proposed using body-free simulations to investigate vortex-shedding suppression in sphere wakes. George Karniadakis supervised the project, guided the numerical methodology and research direction, and co-developed the original compressible Nektar solver. Michael Triantafyllou guided the local stability analysis and body-free wake simulations and contributed to the physical interpretation of the suppression mechanism.

\section*{Funding}

This material is based upon work supported by the Defense Advanced Research Projects Agency (DARPA) and the Naval Information Warfare Center (NIWC) Pacific under Contract No. N660012624005.

\section*{Data availability}

\sloppy The time-averaged data, the stability-analysis code, and the scripts that reproduce the figures of this paper are openly available at \url{https://github.com/vanchisen/compressible-sphere-wake}. The compressible flow solver is available from the corresponding author upon reasonable request.\par\fussy

\end{document}